\documentclass[11pt,letterpaper]{article}

\usepackage[utf8]{inputenc}
\usepackage[T1]{fontenc}
\usepackage{mathptmx}
\usepackage[margin=1in]{geometry}
\usepackage{setspace}
\usepackage{amsmath,amssymb}
\usepackage{graphicx}
\usepackage{array}
\usepackage{booktabs}
\usepackage{enumitem}
\usepackage{xcolor}
\usepackage{microtype}
\usepackage{caption}
\usepackage[american]{babel}
\usepackage{csquotes}
\usepackage[style=apa, backend=biber, natbib=true]{biblatex}
\DeclareSourcemap{
  \maps[datatype=bibtex, overwrite]{
    \map{
      \step[fieldsource=entrykey, match=\regexp{\AKestin2025AITutor\Z}, final]
      \step[fieldset=pages, fieldvalue={Article 17458}]
    }
    \map{
      \step[fieldsource=entrykey, match=\regexp{\ABastani2025GenAI\Z}, final]
      \step[fieldset=pages, fieldvalue={Article e2422633122}]
    }
    \map{
      \step[fieldsource=entrykey, match=\regexp{\Arasmussen2015coordination\Z}, final]
      \step[fieldset=booktitle, fieldvalue={Insights and Recommendations from the {MAA National Study of College Calculus}}]
      \step[fieldset=series, null]
      \step[fieldset=volume, null]
    }
    \map{
      \step[fieldsource=entrykey, match=\regexp{\ANSF2518973\Z}, final]
      \step[typesource=misc, typetarget=online]
      \step[fieldset=urldate, fieldvalue={2026-08-10}]
      \step[fieldset=note, null]
    }
  }
}
\appto{\bibsetup}{\raggedright}

\usepackage[colorlinks=true,linkcolor=blue,citecolor=blue,urlcolor=blue]{hyperref}
\hypersetup{
    pdftitle={Higher Final Exam Scores in Gateway Mathematics Sections with Course-Bound AI Agents: A Retrospective Analysis of the First Pilot of AID-CIF},
    pdfsubject={AI in Education; Gateway Mathematics; Course Coordination; Formative Feedback},
    pdfkeywords={generative AI agents; gateway mathematics; course coordination; formative feedback; DFW rate; fidelity of implementation; quasi-experiment}
}

\newcolumntype{L}[1]{>{\raggedright\arraybackslash}p{#1}}
\newcolumntype{R}[1]{>{\raggedleft\arraybackslash}p{#1}}

\newcommand{\aidcif}{AID-CIF}
\newcommand{\alice}{ALICE}
\newcommand{\awardcite}{\citep{NSF2518973}}

\title{Student Performance Improvement in the Single-Variable Calculus Track with Course-Bound AI Agents: An Analysis of the First Pilot of AID-CIF}

\author{
Juan B. Guti\'errez\thanks{Corresponding author: juan.gutierrez3@utsa.edu}, Reza Aghayan, Armando Arciniega, Zhiyuan Jia, Floran Kacaku,\\
Cody Olsen, Jose Palacios, Ramon Perez, Cynthia Roberts, Darlene Roebuck, \\ Matthew Schurmann, and Tong Wu\\[6pt]
\small Department of Mathematics, University of Texas at San Antonio, San Antonio, TX, USA
}
\date{December 23, 2026}

\begin{document}

\maketitle

\begin{abstract}
\noindent Students who used course-bound AI agents for homework in gateway mathematics scored 8.6 points higher at the end of the term than comparison students of the same instructors with the same first-exam score. They also had half the odds of a withdrawal or a mid-term grade of D or F. Classmates who never used the AI scored like comparison students. These findings come from a retrospective, exploratory analysis of the first pilot of the AI-Enhanced Dynamic Curriculum Integration Framework (\aidcif{}) in four gateway mathematics courses at a public research university in Fall 2026. Nine instructors chose 15 of their sections, with 648 students, to do homework on the \alice{} platform. Of those students, 42\% used the AI. Whole \alice{} sections scored about five points higher than comparison sections of the same instructors on the second exam and six points higher on the final exam, a difference near 0.2 standard deviations, after scoring like them on the first exam. The interval for the final exam excludes zero with sections as the units of analysis and reaches zero with instructors as the units. For whole sections the rate of withdrawal or a mid-term grade of D or F is lower by an amount that is not distinguishable from zero. The AI channel that reached students was a review of work in progress, mostly at the moment of submission. The evidence is observational. Use of the AI was not assigned: the students who used it were ahead by the first exam and did more homework. Instructors chose their sections and graded the exams. Read against the propositions of \aidcif{}, the pilot produced no evidence against an effect on achievement, but it is an incomplete test of that effect, and it does not test the proposed mechanism. We state the design changes that the next iteration needs.

\end{abstract}

\section{Introduction}
\label{sec:intro}

Coordinated multi-section courses and adaptive instruction work by opposite means. A coordinated course holds a common syllabus, common assessments, and a common schedule across sections. Research on undergraduate mathematics identifies coordination as a feature of successful calculus programs \citep{rasmussen2015coordination, rasmussen2021designing}. Adaptive instruction varies what each learner receives. Agents built on large language models compose content at the moment of use. An instructor who adds such agents to a coordinated course therefore adds variation that no author reviewed in advance. The AI-Enhanced Dynamic Curriculum Integration Framework (\aidcif{}) addresses this conflict. It binds agents to each lesson through a curriculum specification. It also places two requirements on the content that the agents deliver: structural coherence and instructional integrity \citep{aidcif2026}.

Experimental evidence on generative AI tutors comes mostly from single courses in which the research team controlled the deployment. A randomized trial found that a purpose-designed AI tutor outperformed in-class active learning \citep{Kestin2025AITutor}. A field experiment found that unrestricted generative help lowered performance once the help was withdrawn. In the same experiment, tutoring safeguards on the same model largely removed the harm \citep{Bastani2025GenAI}. Tutoring systems that select content written in advance have a longer record: a meta-analytic review of 50 evaluations reports a median effect of 0.66 standard deviations \citep{kulik2016effectiveness}.

Coordinated gateway courses differ from these settings in three ways. Many instructors deliver the same course. Each instructor decides which parts of the system students receive. The system is one element of a course whose homework, schedule, and exams are set elsewhere. A study in this setting must report what students received as well as how they scored, because curriculum research uses fidelity of implementation to interpret outcomes \citep{odonnell2008fidelity}.

\subsection{The Platform  Used: ALICE}

\alice{} (Adaptive Learning Intelligence via Cognitive Engines) is the platform through which \aidcif{} was implemented in the courses studied here. 
Two concepts from literary theory shaped the design. The first is the lexia of Barthes, a unit of text whose meaning depends on its relations to other units \citep{barthes1974}. The second is the rhizome of Deleuze and Guattari, a network with no root and no prescribed hierarchy \citep{deleuze1987}.  A central proposition of the first author's own work was that the medium of communication acts upon the message that it conveys \citep{gutierrez2000}. Literatr\'onica, an early system built on that proposition, presented passages to a reader in a sequence that depended on the passages already read \citep{gutierrez2002, gutierrez2004adaptativo, gutierrez2006, gutierrez2008}. 
The National Science Foundation supported the development of \alice{} through an exploratory research award from 2016 to 2019 \citep{nsf1645325}. 

In the courses studied here, the lesson is the fundamental unit of instructional design in \alice{}. Each lesson specifies learning outcomes, tasks, and assessment criteria. These materials set the context in which the AI agents operate. The underlying language models are not fine-tuned. Students complete their assignments within the platform. While a student works, an agent can review the work in progress against the learning outcomes. A conversational tutor can assist the student with the subject matter. When the student submits, an agent drafts an assessment for the instructor. The instructor remains responsible for the assessment and decides what feedback on submitted work reaches the student.

\subsection{The Fall 2026 Pilot}

This article reports the first semester of pilots of \aidcif{} in four coordinated gateway mathematics courses at the University of Texas at San Antonio. Nine instructors taught 15 sections that used the \alice{} platform. Seven of them also taught comparison sections of the same course that did not use it. We ask three questions.
\begin{enumerate}[leftmargin=2em,itemsep=2pt,topsep=4pt]
\item Do sections that were offered the platform score higher on course exams than comparison sections of the same instructor?
\item Does the difference appear where the AI reached students, that is, in the sections whose instructor enabled the AI for students and among the students who used it? Do those students receive fewer grades of D or F and withdraw less often?
\item What did each AI channel of the platform deliver, under which trigger, and what did students do with it?
\end{enumerate}

The principal finding concerns the students who used the AI. Those students scored 8.6 points above comparison students of the same instructors at equal baseline and had half the odds of an interim grade of D, F, or W. For students of the same sections who never used the AI, the estimate is within one point of zero. Whole \alice{} sections also scored higher on the final exam. They scored within about one point of comparison sections of the same instructors on the first exam, about five points higher on the second exam, and about six points higher on the final exam. With 21 sections as the units of analysis, the interval for the final exam excludes zero. With five instructors as the units, it runs from $-0.1$ to $+10.9$ points. The platform's records also show what the label ``AI'' covered in practice. An agent reviewed 85\% of the typed or transcribed answers that students with access submitted, most often at the moment of submission. Feedback text on graded homework, written by the instructor or released from an agent's draft, became visible to students for a quarter of the submitted lessons.

The pilot followed a plan fixed before the term: sections paired under one instructor, non-completion as the primary endpoint, and each iteration treated as a source of design revision. Implementation departed from that plan, and the platform changed twice during the term. The analysis of records reported here is retrospective. The contrast between sections follows the plan in pairing sections by instructor. The contrasts by use were defined after the records were in hand. Instructors chose which sections used the platform, and no student was assigned to use the AI. The instructors also wrote and graded the exams and knew which sections used the platform. The contrast between whole sections is therefore our strongest evidence, although it is observational. The contrasts by use are associations that show among which students the difference appears.

Within those limits the article makes three contributions. First, we estimate the contrast between \alice{} sections and comparison sections with three forms of inference that take whole sections or instructors as the units. Second, we follow the experiment through its branches, from every enrolment in the four courses to every homework question submitted on the platform (Figure~\ref{fig:experiment}), and we report exam scores and interim grades for each branch. Third, we read the results against the propositions of \aidcif{} and list the design changes that follow for the next iteration.

\section{The framework and the propositions examined}
\label{sec:framework}

\aidcif{} is a synthesis of Activity Theory, Technological Pedagogical Content Knowledge, curriculum coherence, and design-based research in which AI agent systems mediate instruction \citep{aidcif2026}. Agents are bound to a lesson through its specification: the learning outcomes, the tasks, and the criteria by which work is judged. Structural coherence requires that the paths and the content that agents deliver stay within the set that the coordinated curriculum admits. Instructional integrity requires delivered content to respect the curriculum's constraints of fact, logic, norm, and format. The framework states four propositions. Table~\ref{tab:props} gives each proposition and the extent to which the records of this pilot bear on it.

\begin{table}[t]
\centering
\caption{Propositions of \aidcif{} \citep{aidcif2026} and their status in this analysis.}
\label{tab:props}
\small
\begin{tabular}{@{}L{0.9cm}L{7.3cm}L{6.9cm}@{}}
\toprule
 & Proposition & Evidence available from the pilot \\
\midrule
P1(a) & Sections that are offered agents bound to each lesson show higher achievement and completion than comparable sections that receive the same coordinated instruction without them. & Exam scores in three courses and quiz scores in a fourth, by section arm. Withdrawals and mid-term grades for every enrolment. Final letter grades are pending. \\
P1(b) & The gain arises through practice in which the learner performs what each outcome names. & Scores by use of the AI, and associations between exam scores and kinds of use among students of the same section. Reviews of homework questions by trigger. No active comparison. \\
P2 & Agent-mediated personalization preserves structural coherence: closure of paths and content, and enacted comparability of sections. & Sections took the same instructor's exams. Rates of inadmissible content were not measured. \\
P3 & The invalidation rate of delivered content stays below a tolerance fixed in advance, and ensembles lower it. & Not examined. Delivered content was not sampled. \\
P4 & The results of P1 and P2 hold across instructors and cohorts, with variation among instructors that is small relative to the average effect. & Five within-instructor contrasts in one cohort. Use of the AI by section. \\
\bottomrule
\end{tabular}
\end{table}

Two statements of the framework govern the reading of P1(a). First, the effect is estimated for all learners in the sections that were offered the agents, whatever use they made of them. Second, a result is interpretable only when three things are on record: the configuration in force, how often the agents behaved as specified, and how many learners used them \citep{aidcif2026}. This pilot has the third record, part of the first, and none of the second. The framework also separates P1(a) from P1(b). A gain can come from added practice or attention under any competent supplement, so a gain does not establish the mechanism.

\section{Setting and intervention}
\label{sec:setting}

\subsection{Courses, sections, and arms}

The pilot ran in Fall 2026 (August~19 to December~11) at the University of Texas at San Antonio, a public research university and a Hispanic-Serving Institution. The four courses are coordinated: sections of a course follow a common syllabus and assign comparable homework and tests. The registrar's roster holds 3,755 enrolments that remained after the census date: 1,203 in 30 sections of MAT~1073 (Algebra for Scientists and Engineers), 538 in 12 sections of MAT~1093 (Precalculus), 1,188 in 28 sections of MAT~1213 (Calculus~I), and 826 in 20 sections of MAT~1223 (Calculus~II).

\begin{figure}[p]
\centering
\includegraphics[width=\linewidth]{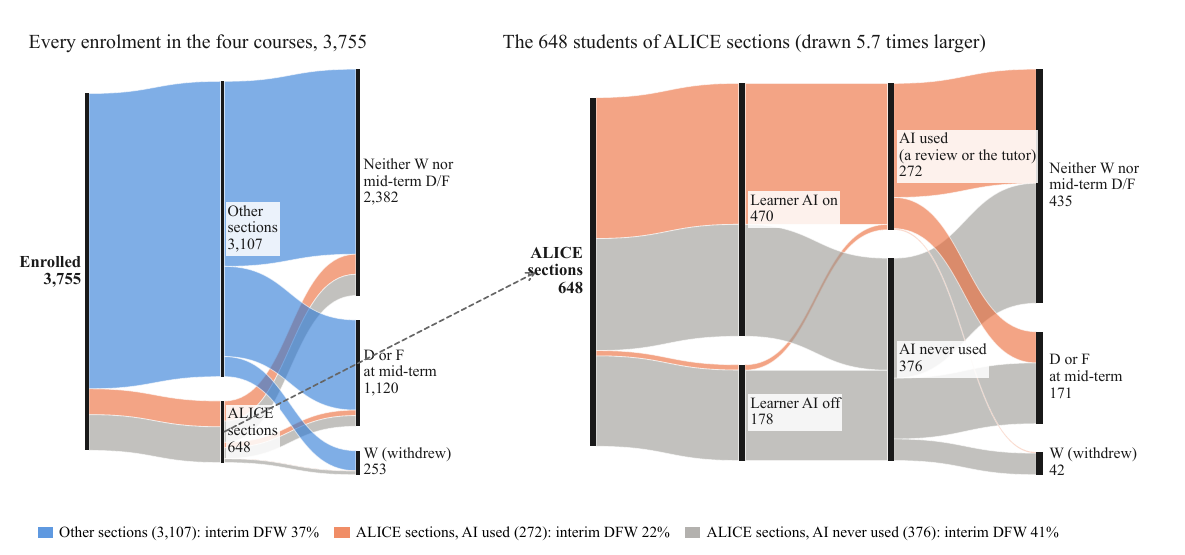}\\[2pt]
{\small\textbf{A.} Students}\\[10pt]
\includegraphics[width=\linewidth]{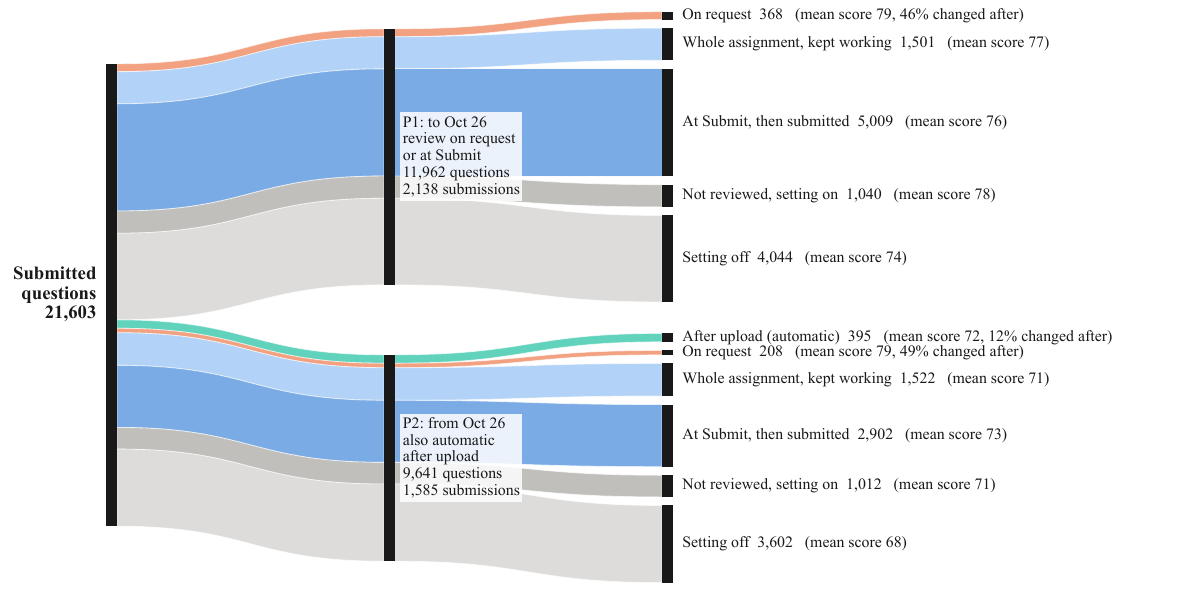}\\[2pt]
{\small\textbf{B.} Homework questions}
\caption{The experiment and its branches. \textbf{A.} Students. Left: every enrolment that remained after the census date in the four courses, by kind of section and by interim outcome. Right: the 648 students of \alice{} sections, by the instructor's setting for the section (learner AI on or off), by use of the AI (at least one AI review or tutor message during the term), and by interim outcome. A color marks the same group of students in both diagrams. Within each diagram, the width of a band is proportional to the number of students. Interim DFW is a withdrawal or a mid-term grade of D or F. A student who withdrew is drawn under W whatever the mid-term grade. The registrar had posted no final grade on December~23, 2026. \textbf{B.} Homework questions. Each of the 21,603 answers that students of \alice{} sections submitted as text, typed or transcribed from an upload, by period (P1 before October~26, 2026; P2 from that date, when a review also started automatically after an upload) and by the AI review that the question received before submission, as inferred from the times of saves (Appendix~F). A question reviewed more than once is counted under the first applicable branch in this order: after upload, on request, whole assignment and kept working, at Submit. ``Setting off'' marks questions of students without access to the AI review. The mean score is the mean midpoint, on a scale of 0 to 100, of the rubric band that the drafting agent proposed for the submitted answer. ``Changed after'' is the share of questions whose answer the student edited after a review of that single question.}
\label{fig:experiment}
\end{figure}

Nine instructors took part, each in one course. A tenth instructor used the platform in MAT~1053 (Mathematics for Business) during the same term. We left that course out of the analysis because its sample was too small for statistical inference: about 100 students were in the sections that used the platform, against about 1,000 in the rest of the course, and few of the 100 used the AI. Each instructor chose which of their sections would use \alice{}, so no section was assigned at random. Students enrolled through ordinary registration. Fifteen sections with 648 enrolments used \alice{}. The other 75 sections of the four courses, with 3,107 enrolments, did not. We use three terms for sections.
\begin{itemize}[leftmargin=2em,itemsep=2pt,topsep=4pt]
\item \emph{Comparison sections} are sections of a participating instructor that did not use \alice{}. Seven of the nine instructors taught at least one.
\item \emph{\alice{} sections with learner AI on} used \alice{} for homework. For some or all of their students, the instructor enabled the two AI channels that serve a learner directly: the AI review and the chat tutor, both described below.
\item \emph{\alice{} sections with learner AI off} used \alice{} for homework. No student of these sections had those two channels enabled on the date of our copy of the platform's database. Ten of the 178 students of these four sections had received AI reviews earlier in the term, all before October~26.
\end{itemize}
Within the \alice{} sections we call a student an \emph{AI user} when the student received at least one AI review or sent at least one message to the tutor during the term. Of the 648 students of \alice{} sections, 272 (42\%) were AI users and 376 never used the AI. Of the 272 AI users, 266 had received at least one review. Figure~\ref{fig:experiment}A shows these branches. Table~\ref{tab:sample} gives the sample for which instructors provided gradebooks. We refer to instructors by the letters A to I. The letters are a reporting convention. They do not conceal identity, because two courses each had a single participating instructor and every instructor is an author.

\begin{table}[t]
\centering
\caption{Sections and students by course and arm in the instructors' gradebooks. For MAT~1073 the outcome is a set of seven mastery topics. The comparison sections of that course were exported as two groups.}
\label{tab:sample}
\small
\begin{tabular}{@{}llccrrr@{}}
\toprule
Course & Arm & Instructors & Sections & Students & With Exam 1 & With Final \\
\midrule
MAT 1093 & Comparison            & A       & 2 & 80  & 80  & 80 \\
         & \alice{}, learner AI on  & A       & 1 & 32  & 32  & 32 \\
         & \alice{}, learner AI off & A       & 1 & 36  & 36  & 36 \\
MAT 1213 & Comparison            & B       & 2 & 83  & 83  & 68 \\
         & \alice{}, learner AI on  & B       & 2 & 79  & 79  & 56 \\
MAT 1223 & Comparison            & C, D, F & 7 & 296 & 289 & 271 \\
         & \alice{}, learner AI on  & C, D, E, F & 4 & 152 & 147 & 136 \\
         & \alice{}, learner AI off & D, E    & 2 & 82  & 80  & 77 \\
\midrule
Exam courses & All arms          & A to F  & 21 & 840 & 826 & 756 \\
\midrule
MAT 1073 & Comparison            & G, I    & 4 & 104 & \multicolumn{2}{c}{quizzes} \\
         & \alice{}, learner AI on  & G, H, I & 4 & 196 & \multicolumn{2}{c}{quizzes} \\
         & \alice{}, learner AI off & H       & 1 & 55  & \multicolumn{2}{c}{quizzes} \\
\bottomrule
\end{tabular}
\end{table}

\subsection{The platform as configured}

\alice{} presents a course as lessons. Each lesson carries its text, its learning outcomes, its tasks, and a rubric with bands. Each task is tied to one outcome of the lesson. In the \alice{} sections of this pilot, students did their homework in the platform from a problem bank available in WeBWorK \citep{gage2002webwork} to all students; ALICE and non-ALICE students solved the same homework problems. A student could write the work by hand and upload a photograph or a scan. A model then transcribed the upload and marked the transcript for the student to verify. Three AI channels operated on a lesson.

\emph{AI review of work in progress.} Before a student's work is submitted, an agent reads the answers against the learning outcomes of the lesson. For each outcome, the review states whether the work addresses it and quotes the student's own words as evidence. The review also asks questions that direct the student to what is missing. The agent is instructed to withhold the correct answer. The platform can add a second agent that locates places where the work contradicts itself and leaves the correction to the student. We did not establish for which reviews the second agent ran. Three events started a review in Fall 2026.
\begin{itemize}[leftmargin=2em,itemsep=2pt,topsep=4pt]
\item \emph{On request.} The student pressed the review button of one question. The button was available all term.
\item \emph{At Submit.} When the student pressed Submit, the platform first reviewed the whole assignment. When the review found something for the student to act on, the student chose between two buttons, one to keep working and one to submit as is. This review ran all term.
\item \emph{After upload.} From October~26, approving the transcript of an uploaded page started a review of that question without a request.
\end{itemize}
We call the weeks before October~26 period P1 and the weeks from that date period P2. A review requires the per-student setting described below. The platform did not store the content of reviews in Fall 2026, so our measures are the review events in the usage ledger and the times at which answers were saved. We know the instructions that the reviewing agent received, but we did not observe what any review said.

\emph{Drafted assessment of submitted homework.} For each submitted item an agent proposed a rubric band and wrote feedback. The draft was visible only to the instructor. A student saw feedback on a submission when the instructor finalized it, either by writing feedback or by releasing the draft. Until October~1 an instructor started the drafting for a section. From October~2 a nightly job drafted every pending submission. The drafting agent did not see the AI reviews.

\emph{Chat tutor.} A student could converse with an agent ensemble about the lesson. Every turn gives the agents the lesson's text, outcomes, tasks, and rubrics, together with the student's responses. The lowest level of help withholds confirmation and asks the student for the work. 
The AI review and the tutor are the channels that serve a learner directly. An instructor enabled them student by student. 

The usage ledger records the model behind each call. In the four courses, Claude Opus~4.8 produced the transcriptions. Claude Sonnet~4.6 produced the drafted assessments and the AI reviews. The ledger attributes tutor exchanges to several models from three providers (Anthropic, OpenAI, and Google), as the ensemble design intends. We did not analyze the tutor configuration in force for each exchange.

The platform implemented two elements of the framework. It bound agents to lessons, and it applied the rule that an agent's judgment of submitted work reaches a student only through an instructor. It did not yet measure the two requirements of the framework, structural coherence and instructional integrity, because no one sampled delivered content for admissibility or validity during the term.

\subsection{The comparison condition}

Comparison sections had the same instructor, syllabus, and exams as that instructor's \alice{} sections. They did their homework outside \alice{}, directly in WeBWorK. Students in every section could use general-purpose AI assistants on their own. The contrast is therefore between a course-bound platform and whatever unbound assistance students found, as \aidcif{} anticipates.

\section{Methods}
\label{sec:methods}

\subsection{Design and its relation to the pilot plan}

The present analysis follows the program's plan for the pilots in pairing sections by instructor, but it departs from the plan in three respects. The plan pairs intervention and comparison sections under one instructor and names non-completion (a grade of D or F, or a withdrawal) as the primary endpoint. It pools nine pilots over three years for the confirmatory test and treats the analysis of each iteration as descriptive. The plan describes a single pilot of fifty students per arm as underpowered. By its calculation, detecting an odds ratio of 0.68 for non-completion with 80\% power requires about 275 students per arm, before any correction for clustering. The comparison of interim DFW in this article has 474 students of \alice{} sections and 579 students of comparison sections. The first departure is that the present analysis is retrospective: we chose the models after seeing the records. The second is that its outcomes are exam and quiz scores and an interim measure of non-completion, because final letter grades were not available when we wrote. The third is that its baseline is the first exam, because no measure taken before the term (placement score or prior grade point average) was in hand. The first exam was given after several weeks of instruction, so it is a measure taken after the platform was in use. Adjusting for a variable that the intervention can affect biases the estimate of the total effect \citep{montgomery2018posttreatment}. We therefore report unadjusted and change-score estimates beside the adjusted ones.

\subsection{Data sources and linkage}

We combined three sources. Scores come from the instructors' gradebooks: four exams (Exam~1, Exam~2, Exam~3, and the Final) in MAT~1093, MAT~1213, and MAT~1223, and seven mastery topics scored out of 10 in MAT~1073. Registration status with its date and the mid-term grade of every enrolment in the four courses come from the registrar's class roster of December~23, 2026. Use of the platform comes from a copy of the platform's database taken on the same day. We linked students among the sources by institutional identifier. For accounts that lacked the identifier, we used a unique match on name within the course. Of 632 students listed in the gradebooks of \alice{} sections, 629 were linked to a platform account. Of 650 registrar enrolments in \alice{} sections (648 after the census date), 634 were linked. A student without a linked account counts as a student who never used the AI. Three students of comparison sections had an account in the \alice{} space of their course. We kept those students in their section of record.

\subsection{Outcomes}

The outcome for the exam courses is the score on each exam as a percentage of the points available. The instructors wrote and graded the exams, knowing which sections used \alice{}. We make all contrasts of scores within an instructor, so each contrast compares sections that took that instructor's exam under that instructor's grading.

Gradebooks differ in how they record a missed exam. On the Final, the gradebooks of Instructors A and D record a missed exam as a score of zero (25 and 30 scores). The other gradebooks leave it blank, apart from one zero under Instructor C. The Final therefore has 56 zeros, 38 of them in comparison sections. The main analyses keep scores as recorded. Two sensitivity analyses apply one rule to every gradebook: the first sets every zero aside, and the second counts every missed Final as a zero.

For analyses that span the four courses we use an \emph{end-of-term score} and a \emph{baseline}. In the exam courses they are the Final and Exam~1. In MAT~1073 they are the mean of mastery topics 2 to 7 and the score on topic 1, each as a percentage.

\emph{Interim DFW.} The registrar had posted no final grade when we wrote, so we use an interim measure of non-completion. We count an enrolment as an interim DFW when the registrar recorded a withdrawal with a grade of W at any time in the term or a mid-term grade of D or F. Mid-term grades were reported in October, during P1, for 3,676 of the 3,755 enrolments, and 253 enrolments ended in a W. 

\subsection{Statistical analysis}

\emph{The contrast between sections.} The estimand is the difference in mean outcome between sections that were offered \alice{} and comparison sections of the same instructor. Every student of a section who has the scores that a model requires counts in its arm, whatever use the student made of the platform. The platform was assigned to whole sections, so students of a section share whatever else distinguishes that section. Tests that treat students as independent therefore overstate precision \citep{hedges2007icc}. We report three forms of inference that differ in the unit they take as independent.

(i) A student-level model regresses the outcome on the \alice{} indicator, Exam~1, and instructor fixed effects over all students. Its standard errors are clustered by section (the CR1 estimator), and its reference distribution is $t$ with 20 degrees of freedom for 21 sections \citep{cameron2015practitioner}. (ii) A permutation test over sections reassigns the arm labels among each instructor's sections, holding fixed the number of \alice{} sections per instructor. It recomputes the coefficient of the student-level model under each of the 2,592 possible assignments. The $p$ value is the share of assignments with a coefficient at least as large in absolute value as the observed one \citep{imbens2015causal}. The test takes each of those assignments as equally likely. Because instructors chose their sections, the design does not guarantee that condition. We read this $p$ value as a check that does not depend on the distribution of scores. (iii) For each of the five instructors who taught both \alice{} and comparison sections in the exam courses, we estimate the contrast with heteroskedasticity-consistent (HC1) standard errors, which treat that instructor's students as independent. We pool the five contrasts by random effects \citep{dersimonian1986meta}, with the Hartung-Knapp interval on four degrees of freedom and its variance factor truncated at one \citep{inthout2014hksj, knapp2003improved}. The third form is the closest to the pilot plan. It is also the most conservative, because it takes five instructors as the independent units.

Instructor E taught two \alice{} sections and no comparison section. Those sections inform the coefficient of Exam~1 in the student-level model and carry no information about the contrast. Appendix~A adds a wild cluster bootstrap \citep{cameron2008bootstrap} and a regression of the 21 section means. We express effects in percentage points and in units of the standard deviation of scores within sections, which is 26.3 points for the Final. We adjust the $p$ values of the three exams after Exam~1 by the method of \citet{holm1979simple}.

\emph{Contrasts by use.} We compare two groups with students of comparison sections of the same instructors: AI users, and the students of \alice{} sections who never used the AI. The model regresses the end-of-term score on indicators for the two groups, on the baseline with a separate slope for each course, and on instructor fixed effects. Standard errors are clustered by the registrar's sections, and the reference distribution is $t$ with one degree of freedom fewer than the number of sections. A second model compares AI users with classmates who never used the AI, with fixed effects for sections. These contrasts are associations, because students chose whether to work on the platform and instructors chose who had access.

\emph{Interim DFW.} Odds ratios come from logistic regressions with standard errors clustered by section. We report them in two scopes: against comparison sections of the same instructors, with instructor fixed effects, and against every other section of the course, with course fixed effects. The first scope keeps the grading instructor fixed, because instructors assign mid-term grades. The second uses every enrolment.

\emph{Reviews by trigger.} The unit is a question of a submitted assignment whose answer the platform holds as text, typed by the student or transcribed from an upload. We classified each review event by the saves that surround it in the platform's records. A review followed within ten minutes by the submission of the assignment is a review at Submit. A review preceded by the save of exactly one question is a review of that question: after upload when the save carried an uploaded file in P2, and on request otherwise. Any other review covers the whole assignment without a submission after it. Appendix~F gives the rule and its limits.

\emph{Kinds of use among classmates.} Models of use regress the Final on Exam~1 and on counts of use, with fixed effects for sections, so they compare students of the same section. They use HC1 standard errors and $p$ values from the normal distribution.

\emph{Computation and reporting.} Computations used Python (versions 3.11 and 3.12) with NumPy and SciPy. We report no outcome for a group of fewer than ten students. We give rates of interim DFW by use for the four courses together, because the same rates for single courses would expose such groups by subtraction.

\subsection{Human subjects}

The pilot and the analysis reported here were conducted under protocol FY24-25-316, which the university's institutional review board determined to be exempt. The statement on ethics approval at the end of the article describes the records that the protocol covers.

\section{Results}
\label{sec:results}

The pilot yielded three main results. AI users scored 8.6 points above comparison students of the same instructors at the end of the term at equal baseline, whereas students of \alice{} sections who never used the AI scored within one point of comparison students. AI users had half the odds of an interim D, F, or W. Whole \alice{} sections scored 6.0 points higher on the Final than comparison sections of the same instructors. The subsections report the contrast between sections first, because the comparisons by use start from it.

\subsection{\alice{} sections scored higher on the second exam and on the final exam}

\begin{figure}[t]
\centering
\includegraphics[width=\linewidth]{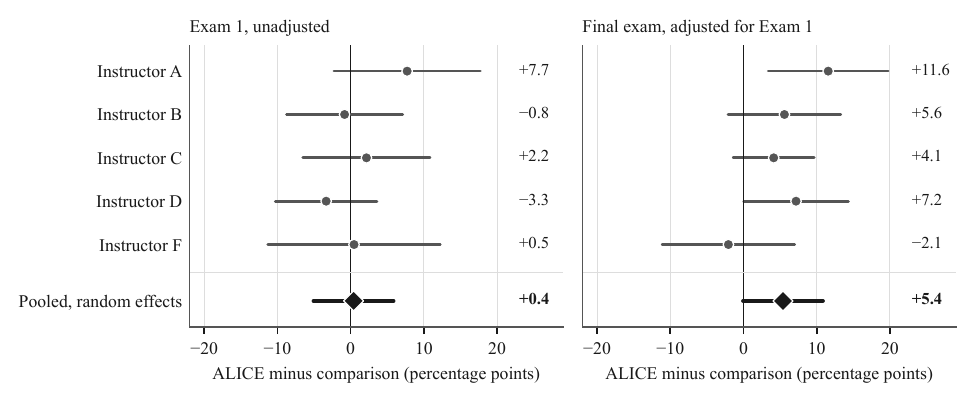}
\caption{\alice{} sections minus comparison sections for each instructor with both kinds of section. Bars for instructors are 95\% intervals from HC1 standard errors, which treat an instructor's students as independent. The pooled bar is the random-effects estimate with its Hartung-Knapp interval.}
\label{fig:forest}
\end{figure}

On the Final, \alice{} sections scored 6.0 points above comparison sections at equal Exam~1 score (CI $+1.9$ to $+10.2$, $p = 0.007$), which is 0.23 standard deviations (Table~\ref{tab:main}). The permutation test over the 21 sections gives $p = 0.016$, and a wild cluster bootstrap gives $p = 0.012$ (Appendix~A). The pooled within-instructor estimate is $+5.4$ points (CI $-0.1$ to $+10.9$, $p = 0.052$). The three forms of inference therefore agree on the size of the difference but differ on its precision: with five instructors as the independent units, the interval reaches zero. Four of the five instructors have a positive contrast, from $+4.1$ to $+11.6$ points (Figure~\ref{fig:forest}). The fifth has $-2.1$.

Exam~2 shows a difference of the same size. The student-level model gives $+4.9$ points ($p = 0.001$; permutation $p = 0.004$). The estimate pooled over instructors is $+4.7$ points (CI $+0.6$ to $+8.8$), with consistent contrasts across instructors ($I^2 = 0\%$). After the Holm adjustment over the three later exams, the $p$ values of the student-level model are 0.003 for Exam~2 and 0.013 for the Final.

On Exam~1, \alice{} sections and comparison sections of the same instructor had scored alike. The student-level model gives a difference of $+1.2$ points (95\% CI $-2.4$ to $+4.7$). The pooled within-instructor difference is $+0.4$ points (CI $-5.1$ to $+5.9$), with five contrasts between $-3.3$ and $+7.7$ and no evidence of heterogeneity ($I^2 = 0\%$). These figures describe the sections at the date of Exam~1 and do not establish that the sections were equivalent before the term, for two reasons. The intervals admit differences of about five points in either direction, and Exam~1 came after several weeks on the platform.

The estimate for the Final stays positive in each sensitivity analysis. It is $+4.9$ points ($p = 0.014$) when missed finals recorded as zero are set aside, and $+4.5$ points (CI $-0.2$ to $+9.2$) when every missed Final counts as a zero in every gradebook. It is $+7.4$ points when the adjustment for Exam~1 is dropped and $+5.5$ points when a change score replaces the adjustment. When any one instructor is left out, the estimate lies between $+4.2$ and $+7.2$ points (Appendix~A).

\begin{table}[t]
\centering
\caption{\alice{} sections minus comparison sections of the same instructor, in percentage points. Exams 2, 3, and the Final are adjusted for Exam~1. The clustered columns come from a student-level model with instructor fixed effects and standard errors clustered by section ($t$, 20 df). The permutation column is the exact $p$ over 2,592 reassignments of sections, each taken as equally likely. The random-effects columns pool five within-instructor contrasts with a Hartung-Knapp interval ($t$, 4 df). The column $d$ divides the pooled estimate by the standard deviation of scores within sections. The column $n$ counts the students in the student-level model. The pooled contrasts leave out Instructor E's students (749, 694, 667, and 678 students in the four rows).}
\label{tab:main}
\small
\begin{tabular}{@{}lrrrrrcrr@{}}
\toprule
 & & \multicolumn{2}{c}{Clustered by section} & Permutation & \multicolumn{4}{c}{Pooled within-instructor contrasts} \\
\cmidrule(lr){3-4}\cmidrule(lr){5-5}\cmidrule(l){6-9}
Assessment & $n$ & Estimate (SE) & $p$ & $p$ & Estimate & 95\% CI & $p$ & $d$ \\
\midrule
Exam 1 & 826 & $+1.2$ (1.7) & 0.500 & 0.577 & $+0.4$ & $[-5.1,\ +5.9]$ & 0.850 & $+0.01$ \\
Exam 2 & 768 & $+4.9$ (1.3) & 0.001 & 0.004 & $+4.7$ & $[+0.6,\ +8.8]$ & 0.033 & $+0.18$ \\
Exam 3 & 739 & $+3.1$ (2.0) & 0.143 & 0.134 & $+2.6$ & $[-6.4,\ +11.7]$ & 0.465 & $+0.11$ \\
Final exam & 747 & $+6.0$ (2.0) & 0.007 & 0.016 & $+5.4$ & $[-0.1,\ +10.9]$ & 0.052 & $+0.21$ \\
\bottomrule
\end{tabular}
\end{table}

\subsection{The advantage appears among the students who used the AI}

We made three comparisons, at three levels of the experiment, to learn whether the advantage appears where the AI channels that serve a learner directly were in use. We report them from the most precise, the comparison of students by use, to the least precise, the comparison of sections.

\begin{figure}[t]
\centering
\includegraphics[width=\linewidth]{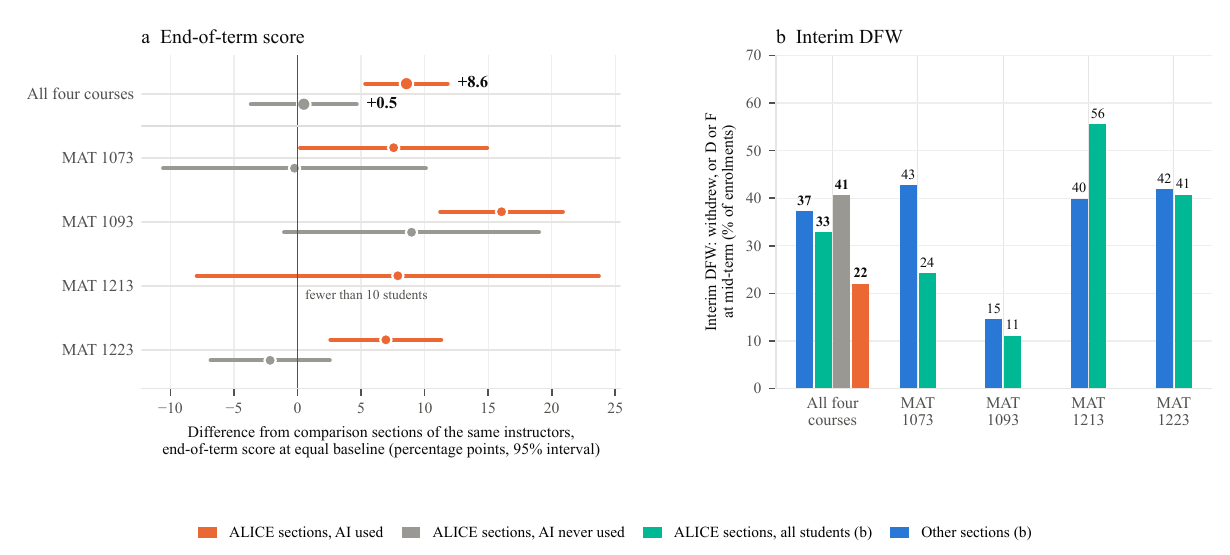}
\caption{Scores and interim grades by use of the AI. \textbf{a.} End-of-term score of AI users and of students of \alice{} sections who never used the AI, minus the score of comparison students of the same instructors at equal baseline, with 95\% intervals (the estimates of Table~\ref{tab:pop}). \textbf{b.} Interim DFW (a withdrawal, or a mid-term grade of D or F) as a percentage of enrolments: for the four courses together by use of the AI, and for each course by kind of section. Rates by use are not drawn for single courses, where they would expose groups of fewer than ten students.}
\label{fig:pop}
\end{figure}

\emph{AI users and students who never used the AI.} AI users scored 8.6 points above comparison students at the end of the term at equal baseline (CI $+5.3$ to $+11.8$, $p < 0.001$). For students of \alice{} sections who never used the AI, the estimate is $+0.5$ points (CI $-3.7$ to $+4.6$). Table~\ref{tab:pop} and Figure~\ref{fig:pop}a compare the two groups of students of \alice{} sections with comparison students of the same instructors. The model holds the students with both scores: 262 AI users, 324 students of \alice{} sections who never used the AI, and 513 comparison students in 30 sections. The estimate for AI users is positive in each of the four courses: $+7.6$ in MAT~1073, $+16.1$ in MAT~1093, $+7.9$ in MAT~1213, and $+7.0$ in MAT~1223. In the exam courses it is $+8.9$ points on the Final (CI $+4.9$ to $+12.9$), which is 0.34 standard deviations. The difference between the two groups of \alice{} students in the same model is 8.1 points (CI $+5.3$ to $+10.9$).

The estimate for AI users stays close to $+8.6$ points under other choices (Appendix~C). It is $+7.4$ points with zeros set aside and between $+7.3$ and $+9.8$ when any one course is left out. It is $+8.5$ when the model is restricted to the seven instructors who taught both kinds of section, and $+8.9$ when a user is a student with at least one review. Among classmates of the same section, however, the lead of AI users is 7.3 points, and it falls to 2.3 points at equal homework volume (see the subsection on selection into use and homework volume).

The section contrast is close to the average of the two groups of students. Of the students of \alice{} sections in the model of the exam courses, 53\% were AI users (179 of 335). A difference of 8.9 points for that share and of 0.8 points for the other students averages 5.1 points over a section. The same model with a single indicator for \alice{} sections gives 5.9 points. This calculation is arithmetic on one set of scores and adds no independent evidence. It shows that the students who never used the AI contribute almost nothing to the section contrast.

\emph{Classmates with and without access.} Among 222 students in the seven sections of the exam courses with learner AI on, the per-student setting was enabled for 149. At equal Exam~1 score, those students scored 6.5 points higher on the Final than the 73 classmates without the setting (SE 3.1, $p = 0.034$). The two groups of classmates scored alike on Exam~1 ($-0.5$ points, SE 4.8). The setting is the one on record on the date of the database copy. Of the students without it, 27\% had received a review earlier in the term (Appendix~E), so the two groups differ less in exposure than their labels suggest.

\emph{Sections with learner AI on and off.} Sections with learner AI on scored higher than sections with learner AI off, but the difference depends on one instructor. A student-level model with both kinds of \alice{} section and instructor fixed effects gives $+7.8$ points on the Final for sections with learner AI on (SE 2.2, $p = 0.002$). For sections with learner AI off it gives $+0.7$ points (SE 2.6, $p = 0.78$). Each estimate is against comparison sections and adjusted for Exam~1. The difference between the two kinds of \alice{} section in that model is 7.1 points (CI $+1.5$ to $+12.6$, $p = 0.015$). That difference depends on Instructor E, whose two sections have no comparison section and differed by 16 points on Exam~1. Without those two sections the difference is 3.7 points (CI $-1.6$ to $+9.1$). The two instructors who taught a section with learner AI off beside comparison sections have contrasts of $+6.4$ and $+4.5$ points for that section. Three instructors taught both kinds of \alice{} section. Under each of them the section with learner AI on scored higher on the Final: by $+10.9$ (A), $+4.2$ (D), and $+14.9$ (E) points. Three pairs are too few to establish that difference (pooled $+10.1$ points, with an interval from $-4.0$ to $+24.3$ on two degrees of freedom; Appendix~B). The sections with learner AI off were also not free of the review, because ten of their 178 students received reviews before October~26.

\begin{table}[t]
\centering
\caption{End-of-term score of students of \alice{} sections, by use of the AI, minus the score of students of comparison sections of the same instructors, in percentage points at equal baseline (95\% CI). The end-of-term score is the Final in the exam courses and the mean of mastery topics 2 to 7 in MAT~1073. The baseline is Exam~1 or mastery topic 1. The model has instructor fixed effects, a baseline slope per course, and standard errors clustered by the registrar's sections ($t$ with one degree of freedom fewer than the number of sections). The intervals for single courses rest on 4 to 13 sections and are approximate. The estimate is withheld for a group of fewer than ten students.}
\label{tab:pop}
\small
\setlength{\tabcolsep}{3.5pt}
\begin{tabular}{@{}lrrrrll@{}}
\toprule
 & & \multicolumn{3}{c}{Students} & \multicolumn{2}{c}{Difference from comparison students} \\
\cmidrule(lr){3-5}\cmidrule(l){6-7}
Courses & Sections & Comparison & Never used & AI users & AI users & Never used \\
\midrule
All four courses        & 30 & 513 & 324 & 262 & $+8.6$ $[+5.3,\ +11.8]$ & $+0.5$ $[-3.7,\ +4.6]$ \\
Exam courses (Final)    & 21 & 412 & 156 & 179 & $+8.9$ $[+4.9,\ +12.9]$ & $+0.8$ $[-3.5,\ +5.1]$ \\
\midrule
MAT 1073 & 9  & 101 & 168 & 83  & $+7.6$ $[+0.2,\ +14.9]$  & $-0.2$ $[-10.6,\ +10.1]$ \\
MAT 1093 & 4  & 80  & 43  & 25  & $+16.1$ $[+11.2,\ +20.9]$ & $+9.0$ $[-1.1,\ +19.0]$ \\
MAT 1213 & 4  & 68  & $<10$ & 51  & $+7.9$ $[-7.9,\ +23.7]$  & withheld \\
MAT 1223 & 13 & 264 & 108 & 103 & $+7.0$ $[+2.6,\ +11.3]$  & $-2.2$ $[-6.8,\ +2.5]$ \\
\bottomrule
\end{tabular}
\end{table}

\subsection{AI users had half the odds of an interim D, F, or W}

The odds of an interim DFW among AI users were half the odds among comparison students of the same instructors (odds ratio 0.48, CI 0.34 to 0.67, $p < 0.001$; Table~\ref{tab:dfw}). Among the 1,053 enrolments in the sections of the seven instructors who taught both kinds of section, 21.2\% of AI users had withdrawn or held a mid-term grade of D or F, against 34.0\% of the students of comparison sections. Against the 3,107 enrolments in every other section of the four courses, where the rate was 37.3\%, the odds ratio is 0.43 (CI 0.24 to 0.79, $p = 0.006$). Nearly all AI users (96\%) had used the AI before October~26. With only those students counted as users, the odds ratio against comparison sections of the same instructors is 0.44 (CI 0.31 to 0.63). The rate among AI users was below the rate of the other sections of the course in MAT~1073, MAT~1093, and MAT~1223, but it was not below that rate in MAT~1213 (Appendix~D).

For whole \alice{} sections the rate of interim DFW was lower than in the sections they are compared with, but the intervals of the odds ratios include one. The odds ratio is 0.89 against comparison sections of the same instructors (30.2\% against 34.0\%; CI 0.67 to 1.19) and 0.77 against every other section of the course (32.9\% against 37.3\%; CI 0.50 to 1.18). Figure~\ref{fig:pop}b gives the rates by course. Students of \alice{} sections who never used the AI had a higher rate than comparison students (39.7\%; odds ratio 1.65, CI 1.09 to 2.50).

Part of the difference between users and other students follows from the definition of use. A student who withdraws early, or who stops working, has little chance to become an AI user, so withdrawal can cause non-use \citep{suissa2008immortal}. A mid-term grade of D or F alone, among the students who have a mid-term grade, gives an odds ratio of 0.50 for AI users (CI 0.35 to 0.71). This figure does not remove the dependence, because a student who stops working early also earns a low mid-term grade and leaves little use on record. Among students still enrolled on October~26, withdrawals after that date were fewer in \alice{} sections than in other sections (under 1\% against 1.3\%; odds ratio 0.38, CI 0.11 to 1.30). No student who had used the AI before that date withdrew afterwards (Appendix~D).

\begin{table}[t]
\centering
\caption{Interim DFW (a withdrawal, or a mid-term grade of D or F) in \alice{} sections and in two reference groups. Odds ratios come from logistic regressions with standard errors clustered by section. The first block has instructor fixed effects and covers the seven instructors with both kinds of section (26 sections). The second block has course fixed effects and covers every enrolment (90 sections; 89 in the row of AI users, because one \alice{} section had none).}
\label{tab:dfw}
\small
\begin{tabular}{@{}L{4.6cm}rrrlr@{}}
\toprule
Group & Students & Interim DFW & Reference & Odds ratio [95\% CI] & $p$ \\
\midrule
\multicolumn{6}{@{}l}{\emph{Reference: comparison sections of the same instructors (579 students, 34.0\%)}} \\
All students of \alice{} sections  & 474 & 30.2\% & 34.0\% & 0.89 $[0.67,\ 1.19]$ & 0.44 \\
AI users                           & 245 & 21.2\% & 34.0\% & 0.48 $[0.34,\ 0.67]$ & $<0.001$ \\
Never used the AI                  & 229 & 39.7\% & 34.0\% & 1.65 $[1.09,\ 2.50]$ & 0.017 \\
\midrule
\multicolumn{6}{@{}l}{\emph{Reference: every other section of the course (3,107 students, 37.3\%)}} \\
All students of \alice{} sections  & 648 & 32.9\% & 37.3\% & 0.77 $[0.50,\ 1.18]$ & 0.24 \\
AI users                           & 272 & 22.1\% & 37.3\% & 0.43 $[0.24,\ 0.79]$ & 0.006 \\
Never used the AI                  & 376 & 40.7\% & 37.3\% & 1.11 $[0.72,\ 1.71]$ & 0.65 \\
\bottomrule
\end{tabular}
\end{table}

\subsection{What the AI review delivered and what students did with it}

The AI review was the channel that reached students, mostly at the moment of submission (Figure~\ref{fig:experiment}B). Students of \alice{} sections submitted 21,603 answers that the platform holds as text, typed or transcribed from an upload. These answers are the unit of the counts that follow. Of the 6,393 submitted lessons, 2,585 were uploaded pages without a text answer and lie outside these counts (Appendix~E). For 13,957 of the answers the student had access to the review. An agent reviewed 11,905 of them (85\%) before submission: 87\% in P1 and 83\% in P2. Of the questions with access, 7,911 (57\%) were reviewed when the student pressed Submit and the submission followed, 3,023 (22\%) were covered by a review of the whole assignment after which the student kept working, 576 (4\%) were reviewed at the student's request for that question, and 395 (3\%), all in P2, were reviewed automatically after an upload. The automatic review after an upload, introduced on October~26, therefore added a small branch to a practice in which review at submission was already the rule.

Students acted on the reviews of single questions. After a review that they had requested, students edited their answer for 47\% of the questions (272 of 576; 46\% in P1 and 49\% in P2). After an automatic review that followed an upload, they edited 12\% (47 of 395). Of the 174 students who received a review of a single question, 107 edited at least one answer afterwards. The same measure is not available for reviews of whole assignments, because the platform reviewed typed text before saving it.

Heavier use of the review goes with higher scores on the Final among classmates with the same Exam~1 score and the same homework volume. Each review event in the usage ledger goes with $+0.09$ points on the Final (SE 0.03, $p < 0.001$). The estimate holds when the events of one student on one lesson within one minute are counted once ($+0.10$, SE 0.03) and when the count is capped at its 95th percentile ($+0.12$, SE 0.05). The higher scores appear in the highest band of use. Students with 30 or more review events have an adjusted mean of 68.3, against 60.7 for students with none. Students with 1 to 29 events score like students with none (Appendix~G).

When reviewed questions are counted by trigger, the largest coefficients belong to the reviews that students requested. Those coefficients are $+5.1$ points per unit of the logarithm of one plus the count in P1 (SE 2.3, $p = 0.028$) and $+6.4$ in P2 (SE 3.4, $p = 0.061$). The coefficients for reviews of whole assignments are $+1.1$ and $+0.7$, and the coefficient for reviews after an upload is $+2.7$. With the number of lessons submitted added to that model, the coefficients of requested reviews are $+3.7$ (SE 2.5) and $+2.0$ (SE 4.0). The model therefore does not separate the triggers at equal homework volume (Appendix~F).

The two other channels reached fewer students. Seventy-five of the 629 linked students (12\%) sent a message to the tutor, with a median of 3 messages. Tutor messages show no association with the Final. Agents drafted an assessment for 96\% of the 6,398 submitted lessons. Because release required an instructor's action, feedback text became visible to the student for 24\% of the lessons (12\% in the exam courses; Appendix~E). That text was written by the instructor or released from the draft.

\subsection{Selection into use and homework volume}

Because use of the AI was not assigned, two features of the users limit what the contrast by use can show. First, AI users were ahead early. On Exam~1 they scored 4.7 points above comparison students of the same instructors (CI $+0.5$ to $+8.9$), whereas students who never used the AI scored 4.2 points below (CI $-12.4$ to $+4.1$). Exam~1 came after several weeks on the platform, so that lead can contain an early effect as well as a difference in preparation. We cannot separate the two from the records. The estimates by use reported so far hold Exam~1 equal. At equal Exam~1 score, AI users scored above comparison students by 6.5 points on Exam~2, 6.1 points on Exam~3, and 8.9 points on the Final (Appendix~C).

Second, AI users did more homework, because a review runs when a student works on an assignment. Among students of the same \alice{} section, AI users scored 7.3 points above classmates who never used the AI at equal baseline (CI $+3.2$ to $+11.4$). With the number of homework lessons submitted also held equal, the difference is 2.3 points (CI $-0.9$ to $+5.5$). The comparison by per-student setting is less sensitive to homework volume: the difference of 6.5 points on the Final becomes 5.6 points at equal homework volume (SE 2.9, $p = 0.050$). The pilot therefore shows that the higher scores appear among students who did their homework under AI review. We cannot divide that difference among the review, the homework, and the persistence of the students who did both.

\subsection{Reviews and the homework score of the same question}

Reviewed answers did not receive higher drafted scores than unreviewed answers. For students with access to the review, we compared the same student across questions and the same question across students (13,651 questions, 230 students). The drafted score of a reviewed answer differs from that of an unreviewed answer by $-0.4$ to $+1.1$ points on a scale of 100, depending on the trigger, with standard errors near 1.8 (Appendix~F). Answers that students edited after a review of the question score 0.5 points above answers left unchanged (SE 2.0). Three features of the data limit this comparison. The score is the midpoint of a rubric band proposed by an agent, a coarse measure. The review withholds the correct answer by design. The agent reviewed 85\% of the questions with access, so the unreviewed reference group is small. Within those limits, we find no sign that the association between use of the review and exam scores passes through higher scores on the reviewed homework answers.

\subsection{Variation among exams, courses, and instructors}

The estimates are positive on each of the three later exams, but they differ in precision. On Exam~3 the student-level estimate is $+3.1$ points ($p = 0.14$), and the pooled estimate is $+2.6$ points with an interval from $-6.4$ to $+11.7$. The contrasts on that exam differ among instructors ($I^2 = 70\%$): $+11.7$ for Instructor C and $-9.9$ for Instructor F. A proxy for completion shows no difference between arms. The proxy is sitting the Final with a non-zero score among students with a non-zero score on Exam~1. The difference between arms is $+0.5$ percentage points (CI $-5.7$ to $+6.7$; Appendix~A).

The courses differ in the interim outcome and in the share of AI users. In MAT~1213 the two \alice{} sections had a higher rate of interim DFW than the other 26 sections of the course (56\% of 81 students against 40\% of 1,107). Fewer of their students sat the Final (56 of 79, against 68 of 83 in the same instructor's comparison sections). The rate among the AI users of those sections was not below the rate of the rest of the course. In MAT~1073 the contrast between sections on the mastery quizzes is small ($+0.34$ of 10 points, CI $-0.18$ to $+0.85$; Appendix~H). One third of the students of its \alice{} sections were AI users (83 of 252). Those users scored 7.6 points above comparison students at equal baseline. A gain of that size for one third of a section averages 2.5 percentage points, or 0.25 quiz points, over the section, which is close to the section estimate. This arithmetic uses one set of scores.

The instructors delivered different interventions. The share of a section's students who were AI users ran from 19\% to 97\% among the sections with learner AI on. The reviews per student ran from 4 to 62 (Appendix~H). Across the eleven \alice{} sections that have a comparison section, sections with more AI users had larger adjusted gaps over the instructor's comparison sections ($r = 0.43$, $p = 0.19$). Eleven sections are too few to confirm that association.

\section{Discussion}
\label{sec:discussion}

\subsection{Answers to the three questions}

The principal finding is that the students who used the AI scored 8.6 points above comparison students of the same instructors and had half the odds of an interim D, F, or W, whereas classmates who never used the AI scored like comparison students. The answers that follow take the three questions in order and state the qualifications of that finding.

\emph{Question 1, the scores of \alice{} sections.} \alice{} sections scored higher than comparison sections on the second exam and on the final exam. Sections that were offered the platform scored like comparison sections of the same instructor on Exam~1. They scored about five points higher on Exam~2 and six points higher on the Final, a difference near 0.2 standard deviations. On Exam~3 the estimate is positive and is not distinguishable from zero. On a benchmark built from randomized field studies of school interventions, effects of 0.20 standard deviations or more on achievement count as large \citep{kraft2020interpreting}. The benchmark is a rough guide here, because the present estimate comes from a comparison without random assignment in a university. The estimate is also a fraction of the effects reported for tutoring systems in controlled evaluations \citep{kulik2016effectiveness, Vanlehn2011The}. Its precision depends on the unit taken as independent. The analyses that take 21 sections as the units reject zero at conventional levels (a regression of the 21 section means does so at the margin, $p = 0.050$). Those analyses rest on the assumption that an instructor's \alice{} sections would otherwise have scored like that instructor's other sections. With five instructors as the units, the interval for the Final reaches zero.

\emph{Question 2, where the difference appears.} The difference appears among the students who used the AI. AI users scored 8.6 points above comparison students, whereas the estimate for classmates who never used the AI is half a point, with an interval from $-3.7$ to $+4.6$. Within a section, students with access scored above classmates without it on the Final after scoring like them on Exam~1. At the level of sections the evidence is weaker: sections with learner AI on scored above sections with it off, but that difference depends on one instructor's pair of sections. AI users also had half the odds of an interim D, F, or W.

These comparisons are associations, and they do not confirm one another. The three comparisons share students and share the ways in which students came to use the AI, so they describe one pattern three times. Students who used the AI were ahead by Exam~1 and did more homework. The interim rate of D, F, and W for whole sections does not depend on a student's choice to use the AI. That rate is lower in \alice{} sections by an amount that is not distinguishable from zero.

\emph{Question 3, what the AI delivered.} The channel that reached students was the AI review of work in progress. It ran on 85\% of the questions submitted by students with access, in most cases when the student pressed Submit. Students edited their answer on about half of the questions for which they requested a review. The number of review events goes with higher scores on the Final at equal homework volume. The other two channels reached fewer students: one student in eight sent a message to the tutor, and feedback text on graded homework became visible to students for a quarter of the lessons.

\subsection{Reading the results against the propositions}

\emph{P1(a), the effect.} The pilot produced no evidence against P1(a), but it is an incomplete test of that proposition. Under \aidcif{}, evidence against P1(a) is a comparison of adequate precision that shows no benefit or shows harm. The interval for the Final runs from $+1.9$ to $+10.2$ points with sections as the units and from $-0.1$ to $+10.9$ with instructors as the units. The third exam shows no reliable difference. The test is incomplete for two reasons. First, the record of configuration and of agent behavior that the framework requires is partial. Second, P1(a) also names completion. The endpoint of the plan awaits the final grades. The interim rate of D, F, and W is lower in \alice{} sections, but its interval includes equality.

\emph{P1(b), the mechanism.} The pattern of this pilot is compatible with P1(b) and does not test it. P1(b) states that the gain arises through practice in which the learner performs what each outcome names. The higher scores appear among students who did their homework under review by an agent that was instructed to judge the work against the outcomes of the lesson and to withhold the answer. Students edited their answers after reviews that they requested. The number of review events goes with higher scores on the Final at equal homework volume. Reviewed answers did not receive higher homework scores, so a benefit of the review, if there is one, does not appear as a better answer on the reviewed question. Feedback improves performance when a learner can compare the work with a standard and act to close the difference \citep{sadler1989formative, hattie2007feedback, shute2008focus}. A review at the moment of work meets that condition, whereas feedback released two weeks later cannot \citep{winstone2017supporting}.

None of these observations identifies a cause. Students chose how much homework to do. A student who asks for many reviews differs from a classmate in persistence as well as in the help received. The framework requires an active comparison and a measure of the mediating behavior. The pilot had no active comparison, and the content of the reviews was not stored.

\emph{Fidelity.} The record of delivery defines the intervention that these sections received: homework in a platform that binds each lesson to its outcomes, an AI review at submission for the students with access, a tutor that one student in eight used, and drafted feedback that mostly stayed with instructors. A reader might attribute the section contrast to AI feedback on graded homework. That channel delivered feedback text for 12\% of lessons in the exam courses and for none in the course of Instructor B, whose contrast on the Final is $+5.6$ points. Of the three channels, only the review at the moment of work reached most of the students with access. Reach is a precondition of an effect, but it is no evidence of one.

\emph{P4, consistency across instructors.} We find no support for P4 as worded. P4 states that variation among instructors is small relative to the average effect. The contrasts on the Final run from $-2.1$ to $+11.6$ points around a mean of $+5.4$. On Exam~3 they run from $-9.9$ to $+11.7$. With five contrasts we cannot separate variation in effect from sampling error on the Final. On Exam~3 the variation exceeds what sampling error explains. The pilot does show a source of variation that the framework can address: the share of a section's students who used the AI ran from one in five to nearly all. Among the five instructors with a contrast on the Final, the one with the lowest share of AI users has the one negative contrast.

\emph{P2 and P3.} The pilot bears on one part of P2 and does not examine P3. Students of \alice{} sections took the same instructor's exams as students of comparison sections and did not score lower, which is the part of enacted comparability that one term can show. Closure, the invalidation rate, and the comparison of ensembles with single agents require samples of delivered content. No such sample was taken.

\subsection{Rival explanations}

Several explanations other than the platform could produce differences of this size.

\emph{Selection of sections and students.} Instructors chose their \alice{} sections, and students chose sections at registration. Similar scores on Exam~1 are evidence against large differences in preparation between sections, with two reservations. The interval on Exam~1 admits five points either way. Exam~1 also came after weeks of instruction, so it cannot stand for a measure taken before the term. Sections differ as well in meeting days and time of day, which we did not model. Selection is stronger for the contrasts by use. Access was set student by student, a student became a user by working on the platform, and users led on Exam~1. The contrast by use least exposed to this objection is the comparison of classmates with and without access, who scored alike on Exam~1. That comparison rests on 222 students and on the setting recorded at the end of the term.

\emph{Expectancy and grading.} The instructors volunteered for the pilot, knew which sections used the platform, wrote the exams, and graded them. They also assigned the mid-term grades. An instructor who teaches the same course to two kinds of section can carry practices from one to the other, which could shrink the contrast.

\emph{Homework system.} The contrast compares two ways of doing homework as well as the presence of AI. A section that writes solutions by hand and submits them against stated outcomes practices differently from a section that enters answers in another system, with or without any agent. The sections with learner AI off bear on this explanation, but their estimate ($+0.7$ points against comparison sections, or $+3.2$ without Instructor E) is too imprecise to settle it.

\emph{Attrition and missed exams.} The exam contrasts describe students with a recorded score. Two gradebooks record a missed exam as a zero. A Final score is blank for 12\% of the students of \alice{} sections and 9\% of comparison students. It is zero for 5\% and 8\%. The share of students with a Final above zero is 84\% and 83\%. With zeros set aside the section estimate is $+4.9$ points. With every missed Final counted as a zero it is $+4.5$ points (CI $-0.2$ to $+9.2$). Missed finals recorded as zero thus account for about one point of the section estimate and of the estimate for AI users. Attrition in MAT~1213 was higher in the \alice{} sections, which would raise their mean if weaker students left.

\emph{Multiplicity and selection of results.} We examined four exams, three arms, two groups of students by use, and several models after seeing the data. The Holm adjustment covers the three later exams and nothing else. Estimates that are singled out because they cross a threshold of significance overstate the true effect on average \citep{gelman2014power}.

\subsection{Limitations}

Several features of the design limit the estimates. The analysis is retrospective and exploratory, with one cohort, one institution, and nine instructors. The baseline is a first exam taken during the intervention, because no measure from before the term was available. Assignment was by section and by instructor's choice, with 21 sections in the exam courses and three pairs for the comparison between kinds of \alice{} section. Use of the AI was observed and was not assigned. The outcomes are exams written and graded by instructors who knew the arms. The exams may also differ among instructors. The within-instructor design accommodates such differences, but the differences prevent statements about a common scale. The measure of non-completion is interim: it combines withdrawals over the whole term with mid-term grades. Final letter grades, the planned primary endpoint, are pending. We did not observe use of general-purpose AI assistants outside the course in any arm.

The measures of the AI review are indirect. The platform did not store the reviews, so we know that a review ran but do not know what it said. The assignment of a review to a trigger rests on the timing of saves. The records do not distinguish a review of the whole assignment that a student requested from a review at Submit after which the student chose to keep working. The usage ledger may hold more than one event for one review. The homework score in the comparison of reviewed and unreviewed answers is a rubric band proposed by an agent. The question counts cover answers held as text, but four in ten submitted lessons were uploaded pages without one.

The counts of delivered feedback and the labels of access also depend on the platform's records. The count of delivered feedback rests on our reading of those records: a submission counts as delivered when it was finalized and carries feedback text. The records show that the text was visible, which is less than showing that a student read it. The per-student setting changed for some students during the term, but we could use only its value on the date of the database copy. Ten students of the sections with learner AI off, and 27\% of the students without the setting in sections with learner AI on, had received reviews earlier in the term. The labels ``off'' and ``without access'' therefore describe the end of the term.

The authors took part in the pilot. The first author leads the development of the platform, and the other authors taught the sections.

\subsection{Changes for the next iteration}

Design-based research treats each iteration as the source of the next design \citep{cobb2003design}. Eight changes follow from this one.
\begin{enumerate}[leftmargin=2em,itemsep=2pt,topsep=4pt]
\item \emph{A baseline from before the term.} Obtain placement scores and prior grades from the registrar for every student of the participating sections, and report equivalence at baseline by arm.
\item \emph{A fixed analysis plan.} Register the within-instructor random-effects contrast as the primary analysis, the rate of D, F, and withdrawal from final grades as the primary endpoint, and the thresholds of use and delivery below which a null result is attributed to delivery.
\item \emph{Access to the AI review for every student of an \alice{} section, or access assigned by lot.} In this pilot 42\% of the students of \alice{} sections used the AI, and the higher scores appeared among them. Where every student has access, the section contrast measures the platform with the review available to all. Where access must be limited, a randomized order of access within a section gives an experiment on the offer of access, and use remains a choice of the student.
\item \emph{A record of the AI review.} Store each review with its trigger and the student's choice after it, so that the share of attempts in which the learner performed what the outcome names can be measured and the classification by timing becomes unnecessary.
\item \emph{Delivery of feedback as a designed step.} Decide whether drafted feedback is released by default after a stated interval or stays behind an instructor's action, and record the release and the student's first view of it either way.
\item \emph{Assignment that supports a causal reading.} Where instructors agree, assign the platform among an instructor's sections by lot, and assign the learner AI by section.
\item \emph{A common configuration, stated per section.} Report for each section which channels were on, for whom, and from what date.
\item \emph{Outcomes that limit grader expectancy.} Use common items scored by rubric or by machine across the sections of a course, graded without knowledge of the arm.
\end{enumerate}

\section{Conclusion}
\label{sec:conclusion}

Students who used a course-bound AI platform for homework scored 8.6 points higher at the end of the term than comparison students of the same instructors with the same first-exam score. They also had half the odds of an interim D, F, or W. Classmates who never used the AI scored within half a point of comparison students. These are the principal findings of the first semester of pilots. Whole sections that used the platform scored about five points higher than comparison sections of the same instructors on the second exam and six points higher on the final exam, after scoring like them on the first exam. With sections as the units, the interval for the final exam excludes zero. With five instructors as the units, it runs from $-0.1$ to $+10.9$ points. For whole sections, the interim rate of D, F, and W is lower by an amount that is not distinguishable from zero. The platform's records identify the AI review at the moment of submission as the channel that reached most students with access. They also show that few students used the tutor and that feedback text on graded homework became visible for a quarter of the submitted lessons.

Read against the propositions of \aidcif{}, the pilot produced no evidence against the proposition that sections offered course-bound agents show higher achievement, but it is an incomplete test of that proposition. The results are compatible with the proposition about mechanism, that gains arise through practice in which the learner performs what each outcome names, but they do not test it. They give no support for the proposition that variation among instructors is small relative to the average effect. The evidence is observational: the analysis is retrospective, instructors chose their sections and graded the exams, and the students who used the AI were ahead by the first exam and did more homework. It therefore shows among which students the difference appears and does not establish its cause. The next iteration can test the propositions with a baseline from before the term, a stored record of every review, access to the review for every student or by lot, outcomes graded without knowledge of the arm, and final grades as the endpoint.

\section*{Acknowledgments}
This material is based upon work supported by the National Science Foundation under Award No.~2518973 \awardcite{}. Any opinions, findings, and conclusions or recommendations expressed in this material are those of the authors and do not necessarily reflect the views of the National Science Foundation.

\paragraph{Use of generative artificial intelligence.}
The intervention studied in this article is itself a system of generative AI agents, described in the section on setting and intervention. During the preparation of the manuscript, the first author used the Visual Studio Code extension for Anthropic's Claude Code (Claude Fable~5.2). The AI system wrote the analysis code under the first author's direction, drafted the manuscript from the first author's written directions and the outputs of that code, assembled the reference list, and checked the records of the references added for this article against Crossref. The analysis code ran on the first author's computer against local copies of the gradebooks, of the registrar's roster, and of the platform's database, and it returned aggregate output to the AI system.  The authors take full responsibility for the design of the pilot, the analyses, and the content of the manuscript.

\section*{Statements and Declarations}

\paragraph{Funding.} National Science Foundation, Award No.~2518973.

\paragraph{Competing interests.} J.B.G. leads the development of \alice{}, the platform evaluated in this article. The other authors taught the sections analyzed here. ALICE is operated by Attruvera Technologies, Inc.; J.B.G. and the UT System have ownership of that company. 

\paragraph{Ethics approval.} The pilot was conducted under protocol FY24-25-316, ``Supporting Student Learning and Success in Early Undergraduate Mathematics Courses via AI-Enhanced Education,'' which the institutional review board of the University of Texas at San Antonio determined to be exempt. The protocol's analysis plan compares the outcomes of students who received AI support through \alice{} in a course with those of students who did not. 

\paragraph{Consent to participate.} Students who opted into the study gave written consent under the protocol. The analysis of course and registrar records was conducted as the approved protocol describes. It involved no contact with students and no intervention beyond the instruction they received in their sections.

\paragraph{Data availability.} The gradebooks, the registrar's roster, and the platform's records are education records and cannot be shared. The analysis code and the aggregate tables that underlie every table and figure are available from the corresponding author.

\paragraph{Author contributions.} J.B.G. designed the pilot and the platform, conducted the analysis, and drafted the manuscript. R.A., A.A., Z.J., F.K., C.O., J.P., D.R., M.S., and T.W. taught the participating sections and provided the course records. R.P. taught with the platform in MAT~1053 (Mathematics for Business) during the same term and contributed to the pilot throughout the semester. That course is outside the analysis reported here because few of its students used the AI. C.R. provided technical support to the instructors throughout the semester. All authors reviewed and approved the manuscript. 

\printbibliography

\clearpage
\appendix
\setcounter{table}{0}
\setcounter{figure}{0}
\renewcommand{\thetable}{A\arabic{table}}
\renewcommand{\thefigure}{A\arabic{figure}}

\section{Appendix A. Sensitivity of the contrast between sections}
\label{app:sens}

\emph{Zeros, adjustment, and single instructors.} The contrast on the Final stays positive when zeros are set aside, when the adjustment for Exam~1 changes, and when any one instructor is left out. Setting every zero aside lowers it to $+4.9$ points (SE 1.8, $p = 0.014$) in the model clustered by section, with a permutation $p$ of 0.024. In the pooled within-instructor analysis the same change lowers it to $+4.6$ points (CI $-0.8$ to $+10.1$, $p = 0.078$). About one point of the main estimate therefore comes from missed finals recorded as zeros, which were more frequent in comparison sections. Without the adjustment for Exam~1 the clustered model gives $+7.4$ points (CI $+2.4$ to $+12.5$). With a change score it gives $+5.5$ points (CI $+1.6$ to $+9.4$). Leaving out one instructor at a time moves the clustered estimate between $+4.2$ (without Instructor A, $p = 0.056$) and $+7.2$ (without Instructor F, $p = 0.002$). Instructor A contributes the most to the estimate: without Instructor A the interval of the clustered model includes zero. Without Instructor E's two sections, which have no comparison section, the estimate is the same ($+6.0$ points, SE 2.0, $p = 0.007$). After the Holm adjustment over the three later exams, the $p$ values for the Final are 0.013 (clustered), 0.032 (permutation), and 0.104 (pooled within-instructor). The pooled $p$ value for Exam~2 after that adjustment is 0.099.

\emph{Missed finals under one rule.} Gradebooks differ in the record of a missed Final, so we applied each of two rules to every gradebook. With every zero set aside, the contrast describes the 694 students with a score above zero on Exam~1 and on the Final and is $+4.9$ points. With every missed Final counted as a zero, the model holds the 826 students with an Exam~1 score and gives $+4.5$ points (SE 2.3, CI $-0.2$ to $+9.2$, $p = 0.058$). A Final score is blank for 12\% of the students of \alice{} sections and 9\% of comparison students. It is zero for 5\% and 8\%. The share of students with a Final above zero is therefore the same in the two arms (84\% and 83\%).

\emph{Inference with few sections.} The clustered standard errors use the CR1 correction for the number of clusters and of parameters. A wild cluster bootstrap that imposes the null hypothesis gives $p = 0.007$ for Exam~2 and $p = 0.012$ for the Final. The bootstrap uses Rademacher weights by section and 9,999 draws \citep{cameron2008bootstrap}. We also regressed the 21 section means on the arm, the section mean of Exam~1, and instructor fixed effects. This regression weights sections equally whatever their size. On 13 degrees of freedom it gives $+4.4$ points for Exam~2 (CI $+1.1$ to $+7.7$, $p = 0.013$) and $+5.9$ points for the Final (CI $+0.0$ to $+11.8$, $p = 0.050$).

\begin{figure}[ht]
\centering
\includegraphics[width=\linewidth]{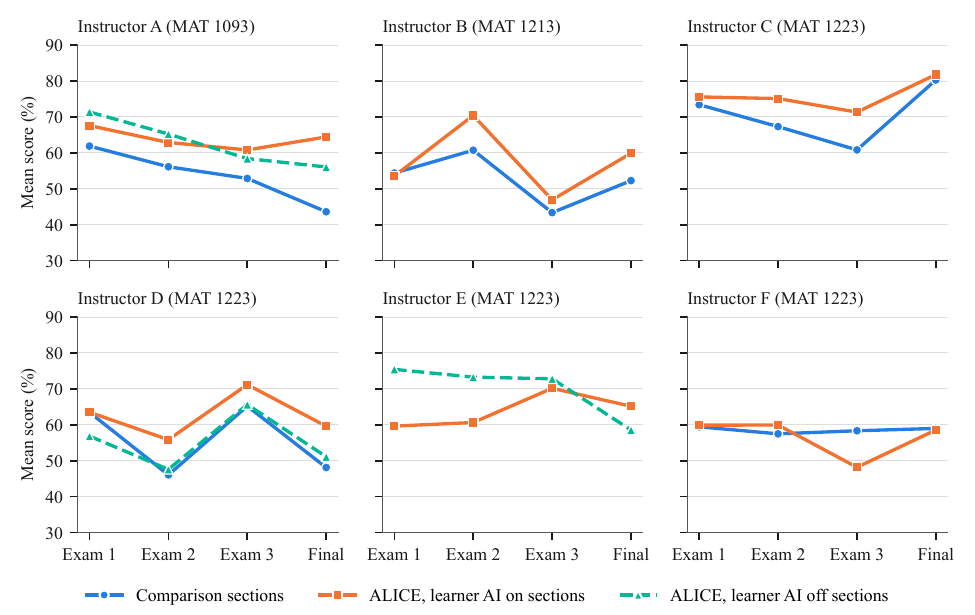}
\caption{Mean exam score by instructor and arm among students with a recorded score on each exam. The gradebooks of Instructors A and D record a missed exam as a zero. Instructor E taught no comparison section.}
\label{fig:traj}
\end{figure}

\emph{Contrasts by instructor.} Table~\ref{tab:instructor} gives the contrasts by instructor. Figure~\ref{fig:traj} shows the mean scores by instructor and arm. On the Final the contrasts range from $-2.1$ (Instructor F) to $+11.6$ (Instructor A). The estimated standard deviation of the true contrasts among instructors is 2.1 points ($I^2 = 24\%$), although five contrasts estimate that quantity poorly. The HC1 standard errors of the table treat an instructor's students as independent, although each instructor taught several sections. They describe the spread of the contrasts. The inference rests on the pooled interval on four degrees of freedom.

\begin{table}[ht]
\centering
\caption{\alice{} sections minus comparison sections by instructor, in percentage points (HC1 standard error). Exam~1 is unadjusted; the later exams are adjusted for Exam~1. Counts are students with Exam~1 and the Final.}
\label{tab:instructor}
\small
\begin{tabular}{@{}lrrrrrr@{}}
\toprule
Instructor & \alice{} $n$ & Comparison $n$ & Exam 1 & Exam 2 & Exam 3 & Final exam \\
\midrule
A & 68 & 80  & $+7.7$ (5.1) & $+2.7$ (3.2) & $+1.5$ (3.9)  & $+11.6$ (4.2) \\
B & 56 & 68  & $-0.8$ (4.0) & $+5.8$ (3.5) & $+2.0$ (3.5)  & $+5.6$ (3.9) \\
C & 42 & 106 & $+2.2$ (4.4) & $+9.1$ (3.5) & $+11.7$ (3.6) & $+4.1$ (2.8) \\
D & 75 & 82  & $-3.3$ (3.5) & $+5.5$ (2.8) & $+4.5$ (2.4)  & $+7.2$ (3.7) \\
F & 25 & 76  & $+0.5$ (6.0) & $+0.2$ (3.7) & $-9.9$ (5.0)  & $-2.1$ (4.6) \\
\bottomrule
\end{tabular}
\end{table}

\emph{Completion.} Among students with a non-zero score on Exam~1, 85.5\% of comparison students (377 of 441), 84.6\% of students in sections with learner AI on (215 of 254), and 87.9\% of students in sections with learner AI off (102 of 116) sat the Final with a non-zero score. In a linear probability model with instructor fixed effects and standard errors clustered by section, the difference between \alice{} and comparison sections is $+0.5$ percentage points (CI $-5.7$ to $+6.7$, $p = 0.86$). The exam contrasts describe students with a recorded score on each exam.

\section{Appendix B. Sections with and without learner AI}
\label{app:arms}

Two comparisons bear on whether the channels that serve a learner directly account for the difference between sections. Each has a weakness.

The first compares each kind of \alice{} section with the same instructor's comparison sections on the Final, adjusted for Exam~1. For sections with learner AI on, the five contrasts are $+17.4$ (A), $+5.6$ (B), $+4.1$ (C), $+9.6$ (D), and $-2.1$ (F), with a pooled estimate of $+6.4$ points (CI $-1.7$ to $+14.4$, $I^2 = 53\%$). Only two instructors taught both a section with learner AI off and comparison sections. Their contrasts are $+6.4$ (A, SE 4.5) and $+4.5$ (D, SE 4.6).

A student-level model with both arms and instructor fixed effects gives $+7.8$ points (SE 2.2) for sections with learner AI on and $+0.7$ (SE 2.6) for sections with learner AI off. The difference between the two coefficients, with their covariance, is $+7.1$ points (CI $+1.5$ to $+12.6$, $p = 0.015$). The estimate for sections with learner AI off is lower than either direct contrast because the model also draws on Instructor E's two sections, which have no comparison section. Without those two sections the same model gives $+6.9$ points (SE 2.3) and $+3.2$ points (SE 2.0), a difference of $+3.7$ points (CI $-1.6$ to $+9.1$, $p = 0.16$). With zeros set aside the full model gives $+6.3$ points (SE 2.1) and $+0.1$ points (SE 2.6), a difference of $+6.2$ points (CI $+0.2$ to $+12.2$). The difference between the two kinds of \alice{} section therefore rests on Instructor E's pair. The label ``off'' also describes the end of the term. Ten of the 178 students of these sections received reviews before October~26 (178 review episodes), and none received a review after that date.

The second compares the two kinds of \alice{} section under the three instructors who taught both. On the Final the section with learner AI on scored higher by $+10.9$ (A), $+4.2$ (D), and $+14.9$ (E) points, with a pooled estimate of $+10.1$ points and an interval from $-4.0$ to $+24.3$ on two degrees of freedom. Three pairs allow eight assignments of the labels, so the smallest two-sided permutation $p$ that the design can produce is 0.25, which is the value observed. With zeros set aside the contrast for Instructor D is $-0.1$. Instructor E's two sections also differed by about 16 points on Exam~1 (means of 59.6 and 75.4), which leaves the adjusted comparison sensitive to the form of the adjustment. On Exam~2 the same three contrasts are $+0.1$, $+5.1$, and $-6.8$. With three pairs we cannot establish a difference between the two kinds of \alice{} section.

The comparison of classmates by per-student setting, reported in the Results, extends to the other exams. Among 222 students in seven sections, six of which contain both kinds of student, the difference between students with and without the setting is $+1.7$ points on Exam~2, $+4.2$ on Exam~3, and $+6.5$ on the Final (SE 3.1, $p = 0.034$), each adjusted for Exam~1. With zeros set aside it is $+7.1$ points on the Final (SE 3.0). The model of this comparison has section fixed effects and HC1 standard errors. Students with the setting enabled also submitted more homework: a mean of 14.4 lessons, against 11.7 for students without it in the same sections and 12.7 for students of sections with learner AI off. When review events are added to the model, the coefficient of the setting falls to $+1.2$ points (SE 3.3). The setting governs access to the review, so the two variables overlap. The model therefore cannot show that the review accounts for the difference.

\section{Appendix C. Checks of the contrast by use}
\label{app:use}

Table~\ref{tab:usecheck} repeats the contrast by use under other choices. In every variant of the end-of-term model, the estimate for AI users stays between $+7.3$ and $+10.9$ points against comparison students. The estimate for students who never used the AI stays within two points of zero. The two instructors without a comparison section add students to the model but do not determine its result: without them the estimates are $+8.5$ and $+0.6$. Six of the 272 AI users had sent tutor messages and received no review. When those six students count with the students who never used the AI, the estimate is $+8.9$. Two rows qualify the contrast. On Exam~1, without any adjustment, AI users were already 4.7 points ahead of comparison students. Among classmates, the lead of AI users falls from 7.3 to 2.3 points when the number of homework lessons submitted is held equal. Among students who submitted at least one lesson, it falls from 5.3 to 2.8 points.

\begin{table}[ht]
\centering
\caption{Variants of the contrast by use, in percentage points (95\% CI). The row for Exam~1 has 825 students and the section model of Table~\ref{tab:main} has 826, because one student of the gradebooks has no counted enrolment in the registrar's roster. The first two blocks compare each group of students of \alice{} sections with comparison students of the same instructors (instructor fixed effects, standard errors clustered by section). The third block compares AI users with classmates of the same \alice{} section who never used the AI (section fixed effects, 15 sections, 13 of which contain both groups).}
\label{tab:usecheck}
\small
\begin{tabular}{@{}L{6.7cm}rll@{}}
\toprule
Variant & Students & AI users & Never used the AI \\
\midrule
\multicolumn{4}{@{}l}{\emph{End-of-term score, four courses}} \\
Main model                                  & 1,099 & $+8.6$ $[+5.3,\ +11.8]$ & $+0.5$ $[-3.7,\ +4.6]$ \\
Zeros set aside                             & 1,046 & $+7.4$ $[+4.1,\ +10.7]$ & $-0.1$ $[-4.2,\ +4.1]$ \\
Without adjustment for the baseline         & 1,109 & $+10.9$ $[+6.6,\ +15.2]$ & $+0.1$ $[-5.8,\ +6.0]$ \\
Without MAT 1073                            & 747   & $+8.9$ $[+4.9,\ +12.9]$ & $+0.8$ $[-3.5,\ +5.1]$ \\
Without MAT 1093                            & 951   & $+7.3$ $[+3.9,\ +10.6]$ & $-1.7$ $[-6.4,\ +3.0]$ \\
Without MAT 1213                            & 975   & $+8.7$ $[+5.3,\ +12.2]$ & $+1.1$ $[-3.3,\ +5.4]$ \\
Without MAT 1223                            & 624   & $+9.8$ $[+5.1,\ +14.5]$ & $+2.0$ $[-4.0,\ +8.1]$ \\
Seven instructors with both kinds of section & 939  & $+8.5$ $[+5.2,\ +11.8]$ & $+0.6$ $[-3.8,\ +5.1]$ \\
A user is a student with at least one review & 1,099 & $+8.9$ $[+5.6,\ +12.3]$ & $+0.2$ $[-3.8,\ +4.2]$ \\
\midrule
\multicolumn{4}{@{}l}{\emph{Each exam, exam courses}} \\
Exam 1, unadjusted                          & 825 & $+4.7$ $[+0.5,\ +8.9]$ & $-4.2$ $[-12.4,\ +4.1]$ \\
Exam 2, adjusted for Exam 1                 & 768 & $+6.5$ $[+3.4,\ +9.6]$ & $+1.9$ $[-1.6,\ +5.3]$ \\
Exam 3, adjusted for Exam 1                 & 739 & $+6.1$ $[+3.4,\ +8.8]$ & $-2.3$ $[-7.6,\ +2.9]$ \\
Final exam, adjusted for Exam 1             & 747 & $+8.9$ $[+4.9,\ +12.9]$ & $+0.8$ $[-3.5,\ +5.1]$ \\
\midrule
\multicolumn{4}{@{}l}{\emph{AI users minus classmates who never used the AI, end-of-term score at equal baseline}} \\
All students of \alice{} sections           & 586 & $+7.3$ $[+3.2,\ +11.4]$ & reference \\
\quad and equal number of lessons submitted & 586 & $+2.3$ $[-0.9,\ +5.5]$ & reference \\
Students who submitted homework             & 536 & $+5.3$ $[+1.1,\ +9.4]$ & reference \\
\quad and equal number of lessons submitted & 536 & $+2.8$ $[-0.4,\ +6.0]$ & reference \\
\bottomrule
\end{tabular}
\end{table}

The raw means show the same pattern as the models. Comparison students have a mean baseline of 64.0 and a mean end-of-term score of 58.5. Students of \alice{} sections who never used the AI have 57.2 and 53.8. AI users have 66.2 and 68.1.

\section{Appendix D. Interim DFW: components, courses, and withdrawals}
\label{app:dfw}

Table~\ref{tab:dfwparts} separates the two components of the interim measure. The difference between AI users and the reference groups appears in the mid-term grade. Withdrawals are rare among AI users and frequent among students of \alice{} sections who never used the AI. The definition of use would produce that pair of results by itself, because a student who withdraws in September has no later weeks in which to use the AI \citep{suissa2008immortal}. For whole \alice{} sections the odds of a withdrawal do not differ from those of the reference sections (odds ratios of 1.06 and 0.98, with intervals that run from 0.60 to 1.73). The two components overlap: of the 253 withdrawals, 152 followed a mid-term grade of D or F, 77 came from students without a mid-term grade, and 24 from students with another grade. The column for the mid-term grade covers the students who have one, whether or not they withdrew later.

\begin{table}[ht]
\centering
\caption{Components of the interim DFW: odds ratios [95\% CI] from logistic regressions with standard errors clustered by section, in the two scopes of Table~\ref{tab:dfw}. Rates are in parentheses.}
\label{tab:dfwparts}
\small
\begin{tabular}{@{}L{3.9cm}ll@{}}
\toprule
Group & Mid-term grade of D or F & Withdrawal (W) \\
\midrule
\multicolumn{3}{@{}l}{\emph{Reference: comparison sections of the same instructors (32.0\% D or F; 7.9\% W)}} \\
All students of \alice{} sections & 0.88 $[0.65,\ 1.17]$ (28.3\%) & 1.06 $[0.65,\ 1.73]$ (7.2\%) \\
AI users                          & 0.50 $[0.35,\ 0.71]$ (20.9\%) & 0.09 $[0.03,\ 0.30]$ (under 1\%) \\
Never used the AI                 & 1.54 $[1.05,\ 2.28]$ (36.5\%) & 3.38 $[1.68,\ 6.80]$ (14.0\%) \\
\midrule
\multicolumn{3}{@{}l}{\emph{Reference: every other section of the course (35.3\% D or F; 6.8\% W)}} \\
All students of \alice{} sections & 0.78 $[0.50,\ 1.21]$ (31.2\%) & 0.98 $[0.60,\ 1.59]$ (6.5\%) \\
AI users                          & 0.46 $[0.25,\ 0.86]$ (21.8\%) & 0.09 $[0.03,\ 0.29]$ (under 1\%) \\
Never used the AI                 & 1.08 $[0.70,\ 1.66]$ (38.2\%) & 1.81 $[0.89,\ 3.71]$ (10.6\%) \\
\bottomrule
\end{tabular}
\end{table}

\emph{Use before October~26.} The order in time does not explain the contrast. Mid-term grades were reported in October, whereas use of the AI is counted over the whole term, so a student could become a user after the grade. Of the AI users, 96\% had used the AI before October~26. With only those students counted as users, the odds ratio for interim DFW is 0.44 (CI 0.31 to 0.63) against comparison sections of the same instructors and 0.41 (CI 0.22 to 0.76) against every other section. For a mid-term grade of D or F the two odds ratios are 0.46 (CI 0.32 to 0.66) and 0.44 (CI 0.23 to 0.83). This check leaves one dependence in place: a student who stopped working in September would still have little use and a low mid-term grade.

\emph{Withdrawals after October~26.} A landmark analysis removes the dependence of use on staying enrolled \citep{anderson1983analysis}. Among the 3,543 students still enrolled on October~26, we classified students by what had happened before that date and counted withdrawals after it. Late withdrawals were under 1\% among the 609 students of \alice{} sections and 1.3\% among the 2,934 students of other sections (odds ratio 0.38, CI 0.11 to 1.30; Fisher's exact $p = 0.098$). None of the 258 students who had used the AI before October~26 withdrew afterwards (Fisher's exact $p = 0.070$ against the other sections). The difference is in favor of the \alice{} sections, but the counts are too small to establish it.

\emph{Courses.} Table~\ref{tab:dfwcourse} gives the rates by course. The rate in \alice{} sections is below the rate of the other sections in MAT~1073 and MAT~1093, one point below it in MAT~1223, and above it in MAT~1213. The rate among AI users is below the rate of the other sections in MAT~1073, MAT~1093, and MAT~1223, but it is not below that rate in MAT~1213. In every course the rate among students who never used the AI is above the rate among AI users. The table gives the rates by use for the four courses together. The same rates for single courses rest in part on fewer than ten students, and the remaining rates would reveal them by subtraction.

\begin{table}[ht]
\centering
\caption{Interim DFW by course: percentage of enrolments (number of enrolments). Rates by use of the AI are given for the four courses together.}
\label{tab:dfwcourse}
\small
\begin{tabular}{@{}lrrrr@{}}
\toprule
 & Other sections & \multicolumn{3}{c}{\alice{} sections} \\
\cmidrule(l){3-5}
Course & & All students & AI users & Never used the AI \\
\midrule
MAT 1073 & 42.7\% (951)   & 24.2\% (252) & & \\
MAT 1093 & 14.6\% (466)   & 11.1\% (72)  & & \\
MAT 1213 & 39.9\% (1,107) & 55.6\% (81)  & & \\
MAT 1223 & 41.9\% (583)   & 40.7\% (243) & & \\
\midrule
All four courses & 37.3\% (3,107) & 32.9\% (648) & 22.1\% (272) & 40.7\% (376) \\
\bottomrule
\end{tabular}
\end{table}

\emph{Students as independent units.} A Mantel-Haenszel estimate stratified by course \citep{mantel1959statistical}, with the interval of \citet{robins1986estimators}, treats students as independent. Against every other section of the course it gives odds ratios of 0.77 (CI 0.64 to 0.93) for all students of \alice{} sections, 0.43 (CI 0.32 to 0.58) for AI users, and 1.11 (CI 0.88 to 1.39) for students who never used the AI. The point estimates equal those of Table~\ref{tab:dfw}. The intervals are narrower because this estimate takes no account of the grouping of students in sections, so we rely on the clustered intervals.

\section{Appendix E. Delivery of drafted feedback}
\label{app:delivery}

Agents drafted an assessment for nearly every submitted lesson, but feedback text became visible to the student for a quarter of the lessons. Table~\ref{tab:delivery} gives the record of delivery and use for the 629 students of \alice{} sections who were linked to a gradebook record. Students submitted 6,398 homework lessons in the platform. An agent drafted an assessment for 6,173 of them (96\%). The drafts were for the instructor. Instructors finalized 3,649 of the submitted lessons (57\%). Of the submitted lessons, 1,512 (24\%) carried feedback text that became visible to the student. That text is of either origin: an instructor wrote or edited it, or released the agent's draft unchanged. The share with feedback text differed by course: 67\% in MAT~1073, 22\% in MAT~1093, 13\% in MAT~1223, and none in MAT~1213, where no submission was finalized. In the three exam courses together, instructors finalized 2,546 of 5,016 submitted lessons (51\%). Feedback text became visible for 580 (12\%). For 438 lessons (9\% of the lessons submitted) the text was delivered before December~5, six days before the term ended. Where feedback was delivered, the median delay from submission was 9 to 20 days depending on the course. In MAT~1073, 82\% of the delivered feedback items were the agent's draft released unchanged. In MAT~1093 and MAT~1223 no delivered item matched a draft word for word, so instructors there wrote or edited the feedback.

The nightly job shortened the time from a submission to its draft: the median of the weekly median delays fell from 118 hours before October~2 to 8 hours after. That change improved what instructors had available. It had no direct path to students, because release remained an instructor's action.

\emph{Counts in different units.} The counts of this article use three units and two groups of students. Table~\ref{tab:delivery} covers the 629 students linked to a gradebook record: 6,398 submitted lessons and 9,798 review events, each event a row of the usage ledger. The analyses that start from the registrar's roster cover the 634 linked enrolments: 6,393 submitted lessons and 9,757 ledger rows. Rows of one student on one lesson within the same minute, counted once, give 7,344 review episodes. The definition of an AI user, Table~\ref{tab:sections}, and the classification of Appendix~F use episodes. A submitted lesson holds several questions. Of the 6,393 submitted lessons, 2,585 were uploaded pages without any answer held as text, and 68 held no answer row. The question counts of Figure~\ref{fig:experiment}B and Appendix~F cover the 21,603 text answers of the other lessons, in 3,723 rounds of submission (2,138 in P1 and 1,585 in P2).

\begin{table}[ht]
\centering
\caption{Delivery and use of the AI channels among linked students of \alice{} sections, whole term. A lesson counts as delivered when the instructor finalized the submission and it carries feedback text. ``Before December~5'' marks delivery at least six days before the term ended. The median delay is computed over the 632 platform accounts linked to a gradebook record, three of which belong to students of comparison sections.}
\label{tab:delivery}
\small
\begin{tabular}{@{}L{6.4cm}rrrrr@{}}
\toprule
 & MAT 1093 & MAT 1213 & MAT 1223 & MAT 1073 & All \\
\midrule
Linked students                                    & 68  & 78    & 233   & 250   & 629 \\
Students with the per-student setting enabled      & 24  & 63    & 84    & 100   & 271 \\
\midrule
\multicolumn{6}{@{}l}{\emph{Drafted assessment of submitted homework}} \\
Lessons submitted                                  & 955 & 1,118 & 2,943 & 1,382 & 6,398 \\
Lessons with an agent's draft                      & 951 & 1,118 & 2,890 & 1,214 & 6,173 \\
Lessons that the instructor finalized              & 606 & 0     & 1,940 & 1,103 & 3,649 \\
Lessons with feedback text delivered               & 211 & 0     & 369   & 932   & 1,512 \\
\quad as a share of lessons submitted              & 22\% & 0\%  & 13\%  & 67\%  & 24\% \\
\quad of which before December 5                  & 211 & 0  & 227   & 875   & 1,313 \\
Median days from submission to delivery            & 12.5 & n/a  & 20.3  & 8.7   &  \\
Students with any feedback text delivered          & 56  & 0     & 28    & 166   & 250 \\
\midrule
\multicolumn{6}{@{}l}{\emph{Channels that serve a learner directly}} \\
Students with at least one AI review               & 23  & 63    & 104   & 81    & 271 \\
AI review events in the usage ledger               & 742 & 1,854 & 6,027 & 1,175 & 9,798 \\
Students who messaged the tutor                    & 10  & 27    & 11    & 27    & 75 \\
\bottomrule
\end{tabular}
\end{table}

The per-student setting governed the AI review. In the exam courses, 190 of 379 linked students (50\%) received at least one AI review. Those students have a median of 24.5 review events over the term (interquartile range 12 to 64). Among students of sections with learner AI on, 92\% of those with the setting enabled on the date of the database copy received a review, against 27\% of those without it. Under 10\% of students in sections with learner AI off received one. Fewer students used the tutor: 48 of 379 (13\%) in the exam courses and 75 of 629 (12\%) in the four courses, with a median of 3 messages per user and a 90th percentile of 50.

\section{Appendix F. AI reviews by trigger}
\label{app:items}

\emph{Classification.} The usage ledger records that a review ran for a student on a lesson at a given minute, without its trigger and without its content. We inferred the trigger from the saves of answers around each review episode, because the records do not hold the button that a student pressed. A review followed within ten minutes by the submission of the assignment, recognized as two or more questions saved within ten seconds, is a review at Submit after which the student submitted. Otherwise, a review preceded within two minutes by the save of exactly one question is a review of that question: after upload when the save carried an uploaded file and the review ran in P2, and on request in every other case. Any other review covers the whole assignment and was not followed by a submission. That last class holds two behaviors that cannot be separated in the records: pressing Submit and then choosing to keep working, and pressing the review button on work that was already stored. Reviews at Submit and reviews of the whole assignment cover every question answered at that moment. Each submitted question is assigned to one branch in the order after upload, on request, whole assignment and kept working, at Submit. Period P2 begins on October~26, 2026, at 16:21 UTC, when the automatic review after an upload was deployed.

Table~\ref{tab:branches} gives the questions by period and branch. In P1 the review reached 87\% of the questions of students with access (6,878 of 7,918), and in P2 it reached 83\% (5,027 of 6,039).

\begin{table}[ht]
\centering
\caption{Submitted homework questions of students of \alice{} sections, by period and review branch. ``Edited after'' is the share of questions whose answer changed after a review of that single question and before grading. The drafted score is the midpoint of the rubric band proposed by the drafting agent, on a scale of 0 to 100. Of the 21,603 questions, 21,100 have a drafted score.}
\label{tab:branches}
\small
\setlength{\tabcolsep}{4pt}
\begin{tabular}{@{}llrrrrr@{}}
\toprule
Period & Review branch & Questions & Share & Students & Edited after & Mean drafted score \\
\midrule
P1 & On request                      & 368   & 3\%  & 132 & 46\% & 78.8 \\
   & Whole assignment, kept working  & 1,501 & 13\% & 107 &      & 77.0 \\
   & At Submit, then submitted       & 5,009 & 42\% & 111 &      & 75.8 \\
   & Not reviewed, setting on        & 1,040 & 9\%  & 101 &      & 77.7 \\
   & Setting off                     & 4,044 & 34\% & 226 &      & 74.2 \\
\midrule
P2 & After upload (automatic)        & 395   & 4\%  & 69  & 12\% & 72.0 \\
   & On request                      & 208   & 2\%  & 72  & 49\% & 78.9 \\
   & Whole assignment, kept working  & 1,522 & 16\% & 87  &      & 70.9 \\
   & At Submit, then submitted       & 2,902 & 30\% & 97  &      & 73.0 \\
   & Not reviewed, setting on        & 1,012 & 10\% & 23  &      & 70.8 \\
   & Setting off                     & 3,602 & 37\% & 164 &      & 68.1 \\
\bottomrule
\end{tabular}
\end{table}

\emph{The same student and the same question.} For students with access to the review, we regressed the drafted score of a question on indicators for its review branch. The model has fixed effects for the student and for the question, and its standard errors are clustered by student (13,651 questions, 230 students, 604 questions of the curriculum). The reference is a question that was not reviewed. The coefficients are $-0.4$ points for a review after upload (SE 1.9, $p = 0.82$), $+1.1$ for a review on request (SE 1.8, $p = 0.55$), $+0.4$ for a review of the whole assignment after which the student kept working (SE 1.8, $p = 0.81$), and $+1.0$ for a review at Submit (SE 1.7, $p = 0.55$). Among the 955 questions that received a review of the single question, an edited answer scores 0.5 points above an unchanged one (SE 2.0, $p = 0.82$). Within P2 alone the unreviewed reference group has 23 students, so the estimates have standard errors near 9 points.

\emph{Reviewed questions by trigger and the end-of-term score.} The sample is the 272 students of sections with learner AI on who had the per-student setting or at least one review and who have both scores. Of these students, 251 are AI users. We regressed the end-of-term score on the baseline, with a slope per course, and on the natural logarithm of one plus the number of reviewed questions of each kind, with section fixed effects and HC1 standard errors. The coefficients are $+5.1$ points for reviews on request in P1 (SE 2.3, $p = 0.028$), $+6.4$ for reviews on request in P2 (SE 3.4, $p = 0.061$), $+2.7$ for reviews after upload (SE 2.2, $p = 0.23$), $+1.1$ for reviews of the whole assignment in P1 (SE 1.2, $p = 0.37$), and $+0.7$ for reviews of the whole assignment in P2 (SE 1.4, $p = 0.61$). With the number of lessons submitted added to the model, by course, the five coefficients are $+3.7$ (SE 2.5, $p = 0.14$), $+2.0$ (SE 4.0, $p = 0.61$), $+2.7$ (SE 2.3, $p = 0.23$), $+0.9$ (SE 1.1, $p = 0.43$), and $+0.5$ (SE 1.3, $p = 0.70$). The coefficients of requested reviews are the largest in both models. We did not test the differences between coefficients. At equal homework volume no coefficient is distinguishable from zero. Reviews of the whole assignment ran for nearly every student who submitted homework with the setting on, so their count follows homework volume. A request for the review of one question, by contrast, is a choice of the student.

\section{Appendix G. Kinds of use among classmates}
\label{app:dose}

\begin{figure}[ht]
\centering
\includegraphics[width=\linewidth]{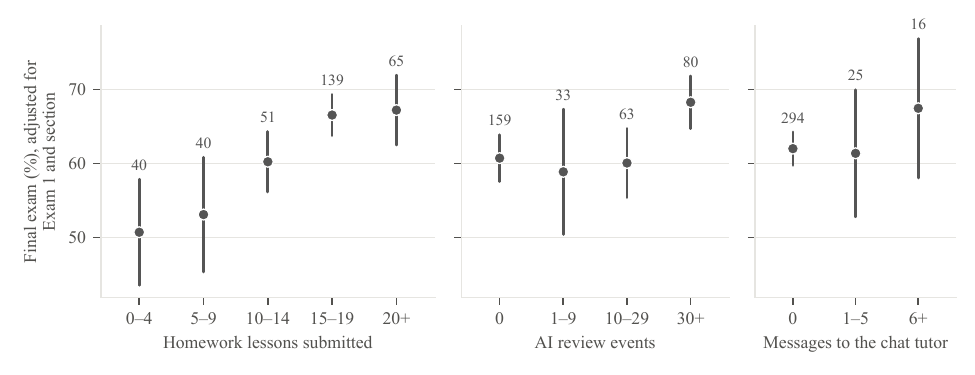}
\caption{Final exam score, adjusted for Exam~1 and section, by three kinds of use among students of \alice{} sections in the exam courses. Bars are 95\% intervals for the mean. The number above each bar is the number of students in the band.}
\label{fig:dose}
\end{figure}

Figure~\ref{fig:dose} and Table~\ref{tab:dose} relate the Final to three kinds of use among the 335 linked students of \alice{} sections in the exam courses who took Exam~1 and the Final. Exam~1 and the section explain 46\% of the variance of the Final.

\begin{table}[ht]
\centering
\caption{Final exam score regressed on kinds of use among students of the same \alice{} section (section fixed effects, Exam~1 as a covariate, HC1 standard errors). Coefficients are percentage points per unit. Model 4 is restricted to students with the per-student setting enabled in sections with learner AI on.}
\label{tab:dose}
\small
\begin{tabular}{@{}L{6.0cm}rrrr@{}}
\toprule
Term & Model 1 & Model 2 & Model 3 & Model 4 \\
\midrule
Homework lesson submitted           & $+1.18$ (0.20) & $+1.29$ (0.20) & $+1.06$ (0.20) & $+0.59$ (0.35) \\
Lesson with feedback delivered before December 5 & & $-1.30$ (1.07) & & \\
AI review event                     & & & $+0.09$ (0.03) & $+0.12$ (0.03) \\
Tutor message                       & & & $+0.04$ (0.04) & $+0.03$ (0.04) \\
\midrule
Students                            & 335 & 335 & 335 & 149 \\
Sections                            & 10 & 10 & 10 & 7 \\
$R^2$                               & 0.53 & 0.53 & 0.54 & 0.54 \\
\bottomrule
\end{tabular}
\end{table}

Each homework lesson that a student submitted goes with 1.2 more points on the Final (SE 0.20, $p < 0.001$). Students at the upper quartile of homework volume (19 lessons with an agent's draft, a count that nearly equals the lessons submitted) had nine lessons more than students at the lower quartile (10 lessons), a difference that corresponds to about 11 points. The count of lessons submitted cannot be told apart from the count of lessons that received an agent's draft: 99\% of submitted lessons received a draft, and the two counts correlate at 0.997 within sections. A reader could therefore take the coefficient as the value of doing homework or as the value of drafted feedback on it. The delivery record supports the first reading. Feedback text became visible to students for 12\% of the lessons submitted in these courses, and for none in MAT~1213. Lessons whose feedback was delivered before December~5 show no added association with the Final (Model~2, $-1.30$ points per lesson, SE 1.07, $p = 0.23$), although that interval is wide.

AI review events have an association of their own at equal homework volume: $+0.09$ points per event (SE 0.03, $p < 0.001$) in Model~3, and $+0.12$ (SE 0.03, $p < 0.001$) among students who had the setting enabled (Model~4), where every student had access to the review. A ledger can hold more than one row for one review. With the rows of one student on one lesson within one minute counted once (6,231 episodes for 8,491 rows in this sample), the coefficient of Model~3 is $+0.10$ points per episode (SE 0.03, $p = 0.002$). With the count of episodes capped at its 95th percentile it is $+0.12$ (SE 0.05, $p = 0.008$).

The higher adjusted means appear only in the highest band of use. Students with 30 or more review events have an adjusted mean of 68.3, against 60.7 for students with none, 58.9 for students with 1 to 9 events, and 60.1 for students with 10 to 29 (Figure~\ref{fig:dose}). An indicator for any review is not associated with the Final at equal homework volume ($+2.6$ points, SE 3.3, $p = 0.42$).

Tutor messages are not associated with the Final in any specification (Model~3, $+0.04$ points per message, SE 0.04, $p = 0.32$). Only 41 students in this sample sent any message, so the estimate is imprecise and does not exclude a benefit for the students who used the tutor heavily.

\section{Appendix H. MAT 1073 and the sections one by one}
\label{app:sections}

\emph{Mastery quizzes in MAT~1073.} No section contrast in MAT~1073 is distinguishable from zero. The contrast uses the mean of seven mastery quizzes scored out of 10, with a standard deviation of 2.7 within sections. Instructor G's \alice{} section and comparison sections have the same mean ($+0.06$ points, CI $-1.07$ to $+1.18$). Instructor I's two \alice{} sections scored $+0.54$ points above the comparison sections (CI $-0.47$ to $+1.56$, 0.20 standard deviations). Instructor H's section with learner AI on scored $+0.51$ points above the section with learner AI off (CI $-0.50$ to $+1.51$). These intervals treat students as independent, because each contrast rests on two or three section groups, so they overstate precision. A model with instructor fixed effects and standard errors clustered by section group gives $+0.34$ points for sections with learner AI on against comparison sections (CI $-0.18$ to $+0.85$, $p = 0.16$). Among students of the same \alice{} section, each homework lesson submitted goes with $+0.36$ quiz points (SE 0.05, $p < 0.001$). Tutor messages show no association. Two features of this course limit the comparison. Instructor I's \alice{} sections met online at scheduled times, whereas the comparison sections were asynchronous. In the online sections an uploaded assignment replaced the quiz for some topics.

\emph{Sections.} Table~\ref{tab:sections} lists the fifteen \alice{} sections. The share of AI users reflects the instructor's setting for the section, the number of students for whom the per-student setting was enabled, and the homework that those students did.

\begin{table}[ht]
\centering
\caption{The fifteen \alice{} sections. Students are registrar enrolments after the census date. Reviews per student is the number of review episodes (ledger rows of one student on one lesson within one minute, counted once) divided by the number of students of the section. The share of AI users describes exposure and is no outcome. The adjusted gap is the mean end-of-term score of the section minus the score predicted from the baseline by a line fitted to the same instructor's comparison students, in percentage points. The gap is blank for instructors without a comparison section.}
\label{tab:sections}
\small
\begin{tabular}{@{}llcrrrr@{}}
\toprule
Course & Instructor & Learner AI & Students & AI users & Reviews per student & Adjusted gap \\
\midrule
MAT 1093 & A & on  & 34 & 71\% & 18.9 & $+17.4$ \\
MAT 1093 & A & off & 38 & under 5\% & 0.0 & $+6.8$ \\
MAT 1213 & B & on  & 45 & 67\% & 14.8 & $+0.7$ \\
MAT 1213 & B & on  & 36 & 81\% & 20.3 & $+11.1$ \\
MAT 1223 & C & on  & 45 & 87\% & 16.9 & $+4.6$ \\
MAT 1223 & D & on  & 39 & 97\% & 62.4 & $+9.6$ \\
MAT 1223 & D & off & 40 & 20\% & 2.6  & $+4.2$ \\
MAT 1223 & E & on  & 38 & 32\% & 19.3 & \\
MAT 1223 & E & off & 45 & under 5\% & 1.7 & \\
MAT 1223 & F & on  & 36 & 19\% & 4.7  & $-1.4$ \\
MAT 1073 & G & on  & 52 & 31\% & 4.2  & $-0.7$ \\
MAT 1073 & H & on  & 36 & 39\% & 7.5  & \\
MAT 1073 & H & off & 55 & 0\%  & 0.0  & \\
MAT 1073 & I & on  & 55 & 47\% & 5.0  & $+10.6$ \\
MAT 1073 & I & on  & 54 & 50\% & 5.1  & $+0.4$ \\
\bottomrule
\end{tabular}
\end{table}

\end{document}